\documentclass[preprint,12pt]{elsarticle}
\usepackage[margin=1in]{geometry}

\usepackage[T1]{fontenc}
\usepackage[utf8]{inputenc}
\usepackage{lmodern}
\usepackage{amsmath,amssymb}
\usepackage{graphicx}
\usepackage{xcolor}
\usepackage{booktabs,longtable,array,calc}
\usepackage{etoolbox}
\usepackage{footnote}
\usepackage{xurl}
\usepackage{url}
\usepackage[hidelinks]{hyperref}
\hypersetup{pdfauthor={Kemal Kirtac},pdftitle={MFAST-Chain: A Tradability-Screened Expert System for On-Chain Event Trading}}
\usepackage{microtype}
\usepackage{caption}
\usepackage{float}
\usepackage[section]{placeins}
\usepackage{adjustbox}

\journal{Expert Systems with Applications}
\makesavenoteenv{longtable}
\AtBeginEnvironment{longtable}{\normalsize\setlength{\tabcolsep}{2.5pt}\sloppy}
\AtEndEnvironment{longtable}{\normalsize}
\makeatletter
\patchcmd\longtable{\par}{\if@noskipsec\mbox{}\fi\par}{}{}
\makeatother
\newcommand{\real}[1]{#1}

\begin{document}
\begin{frontmatter}
\title{MFAST-Chain: A Tradability-Screened Expert System for On-Chain Event Trading}

\author{Kemal Kirtac\\[0.5em]
\textit{Revise and resubmit at Expert Systems with Applications.}\\[0.8em]
\normalsize Department of Computer Science, University College London\\
\normalsize 66--72 Gower Street, London WC1E 6EA, United Kingdom\\[0.35em]
\normalsize Department of Computer Science, University of Warwick\\
\normalsize 6 Lord Bhattacharyya Way, Coventry CV4 7EZ, United Kingdom\\[0.35em]
\normalsize \texttt{kemal.kirtac.21@ucl.ac.uk}}

\begin{abstract}
Decentralized exchanges generate transparent high-frequency trading
traces, but those traces are not automatically usable as trading
decisions. This paper develops MFAST-Chain, a tradability-screened expert
system that converts Ethereum DEX activity into token-hour event
observations, applies liquidity and participation screens, predicts
short-horizon token returns, explains model behavior, and ranks deployable
alerts. Using DEX trade data from January 1, 2024 through January 31,
2026, the final panel contains 551,288 token-hour observations across
1,907 token addresses and 1,791 token symbols. Each row summarizes
volume, buy and sell pressure, transaction count, wallet participation,
pool breadth, order imbalance, and VWAP-based prices. Forward returns are
measured at 1-, 6-, 24-, and 72-hour horizons, with coverage above 98\%.
Event-definition audits show that broad activity screens are too loose,
whereas rules combining volume, directional pressure, trader attention,
and pool breadth produce forecast-relevant event domains. In a
chronological train-2024/test-2025-2026 design, XGBoost reaches AUC 0.736
and balanced accuracy 0.668 for the 1-hour target; a logistic baseline
reaches AUC 0.687 and accuracy 0.656. Walk-forward validation confirms
that predictive value is concentrated at 1-hour and 6-hour horizons and
weakens by 72 hours. A no-leakage deployment audit further shows that
ranked alerts remain sensitive to stable/wrapped-asset exclusions and
cost haircuts. The contribution is a measurement-centered expert-system
architecture for turning noisy on-chain traces into validated,
interpretable, ranked decision support.
\end{abstract}


\end{frontmatter}

\section{Introduction}\label{introduction}

Decentralized exchanges create an unusual decision environment. Trading
intentions, executed swaps, pool activity, and token-level attention are
publicly observable, but these traces arrive at high frequency and are
difficult to convert into reliable trading decisions. A practitioner
does not only need to know that activity increased. The practitioner
must know whether the activity is tradable, whether it is directional,
whether it is sufficiently broad across wallets and pools, and whether
the signal survives realistic timing constraints.

This paper develops MFAST-Chain as an expert-system response to that
problem. The system treats on-chain activity as a structured decision
environment rather than as a collection of isolated trades. Each
token-hour is evaluated through an event-measurement layer,
tradability screens, forward-return labels, chronological prediction
tests, model interpretation, and deployment ranking. The design therefore
places the measurement object, the prediction model, and the operational
alert output inside a single auditable decision-support workflow.

The central claim is that on-chain trading systems should be evaluated
as deployable expert systems rather than as raw prediction exercises. A
token-hour event becomes useful only when it satisfies three conditions:
the event can be identified from information observable at the time, the
event is tradable under tradability constraints, and the event has
measurable predictive value over horizons relevant to execution.
MFAST-Chain operationalizes these conditions by combining event
construction, liquidity and attention features, return labeling,
threshold sensitivity, chronological tests, and walk-forward validation.

The empirical setting uses Ethereum DEX trades. The resulting
event-return panel covers January 2024 through January 2026 and contains
551,288 tradable token-hour events. The setting is public, auditable, and
operational: executed activity, token-level prices, and short-horizon
outcomes can be reconstructed directly from exchange traces. This makes
it possible to evaluate whether the expert system creates useful ranked
alerts rather than merely describing past trading activity.

The paper contributes in five ways. First, it introduces a token-hour
event-measurement layer that turns raw decentralized-exchange traces
into decision-eligible event observations. Second, it validates that
measurement layer through threshold searches and forward-return
diagnostics rather than assuming that all active token-hours are
informative. Third, it compares interpretable and nonlinear model
families under the same chronological design, including logistic
regression, LASSO, random forest, XGBoost, and an MLP classifier.
Fourth, it uses SHAP diagnostics to explain why the best nonlinear model
works, showing that signed buy pressure and wallet participation drive
short-horizon predictions. Fifth, it demonstrates how the expert system
produces operational output by ranking January 2026 token-hour alerts
and evaluating their realized 1-hour and 6-hour outcomes.

The structure of the paper follows a measurement-first expert-system
logic. The analysis first defines the object that the system is allowed
to classify: a tradable on-chain token-hour event. It then validates the
event domain through threshold and outcome checks before estimating
predictive models. The results section proceeds from measurement
validation to model-family comparison, explainable-AI interpretation,
deployment ranking, and robustness checks.

MFAST-Chain does not assume that every active token-hour is a valid
decision event. It compares alternative volume, imbalance,
transaction-count, and wallet-count cutoffs and selects a
high-conviction event rule only after checking short-horizon return
behavior and coverage.

\section{Related work and expert-system contribution}\label{related-work-and-expert-system-contribution}

The paper draws on four connected research streams: expert systems for financial prediction, machine-learning asset pricing, cryptocurrency return predictability, and decentralized-exchange market microstructure. The shared concern across these streams is that a useful prediction system requires more than a high-performing classifier. It also requires a defensible measurement object, temporally valid evaluation, interpretable model behavior, and operational constraints that reflect trading frictions.

Recent work in \textit{Expert Systems with Applications} provides a direct journal-level foundation for this positioning. Cryptocurrency and financial-market expert systems have been evaluated as decision-support or trading systems in daily cryptocurrency trading, cryptocurrency price classification, XGBoost-based stock-market trading, multimodal Bitcoin prediction, and broader stock-market forecasting reviews (Dolatsara et al., 2022; Ortu et al., 2022; Han, Kim, and Enke, 2023; Han et al., 2025; Jiang, 2021; Kumbure et al., 2022). MFAST-Chain extends this stream by moving from price prediction alone to a full on-chain expert-system pipeline that defines tradable token-hour events, validates event thresholds, compares model families, explains nonlinear predictions, and audits ranked deployment outputs.

Park and Yang (2024) provide a relevant measurement-oriented expert-system template. Their study constructs capital-flow event variables, validates those variables, compares linear and nonlinear models, interprets the nonlinear model with SHAP, and reports a practical prediction exercise. MFAST-Chain applies this measurement-first logic to decentralized-exchange trading. The domain object changes from country-year capital-flow events to token-hour on-chain trading events, but the expert-system sequence remains comparable: define the event, justify thresholds, test future outcomes, compare model families, explain the prediction, and show the decision output.

The paper also builds on the broader machine-learning finance literature. Comparative machine-learning designs have become central in empirical asset pricing because tree-based and neural models can capture nonlinear interactions that linear models often miss (Gu, Kelly, and Xiu, 2020). In financial expert-system applications, feature engineering and model-family comparison are also treated as part of the predictive system rather than as implementation details (Yun, Yoon, and Won, 2021). MFAST-Chain follows this approach by comparing logistic, sparse logistic, random forest, XGBoost, and multilayer-perceptron classifiers under a common chronological design.

Cryptocurrency research is especially relevant because crypto returns are driven by market-specific variables, including momentum, network activity, and investor attention, rather than by the same factors that explain traditional asset classes (Liu, Tsyvinski, and Wu, 2021). Studies of investor attention in cryptocurrency markets also show that attention is associated with returns, volatility, and illiquidity (Smales, 2022). The MFAST-Chain event layer translates this insight into observable on-chain measures: wallet participation, transaction count, trading volume, pool breadth, and directional buy/sell pressure.

The decentralized-exchange setting adds a market-microstructure problem. Automated market makers create a new liquidity mechanism in which prices, depth, and trading costs are endogenous to pool structure and order flow (Lehar and Parlour, 2025). Public transaction ordering can also generate execution risks such as frontrunning and miner-extractable value (Daian et al., 2020). For this reason, MFAST-Chain treats volume, pool breadth, trade-size distribution, and buy/sell pressure as components of a decision system, not merely as descriptive controls. The goal is to evaluate whether a token-hour is both predictable and decision-relevant under observable trading conditions.

Finally, the paper is grounded in classic market-microstructure work showing that order flow, liquidity, and trading volume contain information about future prices and execution conditions (Kyle, 1985; Hasbrouck, 1991; Gervais, Kaniel, and Mingelgrin, 2001; Amihud, 2002). The contribution is therefore not a new blockchain data source. It is a measurement-and-prediction architecture that turns public on-chain traces into validated expert-system alerts.

\section{MFAST-Chain expert-system framework}\label{mfast-chain-expert-system-framework}

\subsection{Measurement-tool design questions}\label{measurement-tool-design-questions}

The measurement layer is organized around four design questions. Q1 asks
how raw DEX trades should be aggregated into a decision object that is
observable before future returns are realized. Q2 asks which thresholds
distinguish economically meaningful activity from routine trading noise.
Q3 asks whether the constructed event variables identify token-hours
with different forward-return and tradability profiles. Q4 asks
whether the event variables improve prediction beyond simple
market-activity controls. These questions make the event-construction
stage part of the expert-system contribution rather than a preliminary
data-cleaning step.

MFAST-Chain consists of six linked layers: data ingestion, event
construction, tradability screening, outcome labeling, model estimation,
and deployment ranking. The input is a stream of Ethereum DEX trades.
The event-construction layer aggregates trades to token-hour
observations. The tradability layer keeps token-hours with sufficient
dollar volume, transaction count, wallet participation, and observable
VWAP prices. The outcome layer attaches 1-hour, 6-hour, 24-hour, and
72-hour forward returns. The model layer estimates whether event and
tradability and market-state features predict positive forward returns. The
deployment layer ranks current event observations by predicted
probability.

The event hour is the unit of analysis. A row in the dataset is not an
individual trade and not an external news event. It is a token-hour
event observation: one token during one hour that passes the
system\textquotesingle s event and tradability screens. The row
summarizes aggregate trading activity during that hour and measures
subsequent returns over fixed forward horizons.

The event flags separate activity intensity, directionality, attention,
and market breadth. Large-volume events identify token-hours with dollar
volume above fixed thresholds. Directional-imbalance events identify
token-hours where buy and sell volume are strongly asymmetric.
Trader-attention events identify token-hours with high transaction and
wallet participation. Multi-pool activity identifies token-hours with
activity across several liquidity pools. Because the multi-pool flag
covers most rows, the results treat it primarily as a market-depth
condition rather than as the main event of interest.

\subsection{Event-measurement tool and system boundary}\label{event-measurement-tool-and-system-boundary}

MFAST-Chain defines an event as a token-hour that simultaneously
satisfies a tradability condition and at least one activity condition.
The tradability condition requires a non-missing VWAP price, minimum
dollar volume, minimum transaction count, and minimum wallet
participation. The activity conditions identify high volume, signed
directional pressure, trader attention, and market-breadth activity
across pools. This design separates the system boundary from the
forecasting model: first the expert system decides whether a token-hour
is a valid event for analysis; then the prediction model estimates
whether that event is followed by a positive return over the deployment
horizon.

The expert system generates the following empirical questions. RQ1: Can
on-chain DEX traces be converted into a valid token-hour event-return
panel? RQ2: Which event definitions identify economically meaningful
short-horizon return patterns? RQ3: Do tradability and event
features predict positive forward returns in chronological and
walk-forward tests? RQ4: At which horizons does the signal remain useful
for deployment?

\begin{center}
\fbox{%
\begin{minipage}{0.94\linewidth}
\textbf{Algorithm 1. MFAST-Chain deployment workflow.}
\begin{enumerate}
\item Ingest raw Ethereum DEX trades with timestamp, token identifier, token amount, and dollar amount.
\item Aggregate trades into token-hour observations and compute volume, buy/sell pressure, transaction count, wallet count, pool breadth, trade-size statistics, order imbalance, and VWAP price.
\item Apply the tradability screen: retain token-hours with non-missing VWAP price, minimum dollar volume, minimum transaction count, and minimum wallet participation.
\item Apply event-eligibility screens: flag large-volume, directional-imbalance, trader-attention, and multi-pool activity events.
\item Construct forward-return labels only after the event hour for the 1-, 6-, 24-, and 72-hour horizons.
\item Train models only on historical observations and evaluate them under chronological and walk-forward splits.
\item Explain the selected model using feature-attribution diagnostics and check that the ranked signals are driven by event features rather than identifiers or future information.
\item Rank current eligible token-hours by predicted probability, apply deployment filters, and release top-k alerts with token, hour, probability, volume, wallet count, pool breadth, imbalance, and horizon.
\end{enumerate}
\end{minipage}}
\end{center}

\subsection{Formal MFAST-Chain system definition}\label{formal-mfast-chain-system-definition}

The expert system is defined as a sequence of observable aggregation, event
construction, outcome labeling, model estimation, and deployment-ranking
operators. The notation clarifies that every predictor is observed
during the event hour, while all returns used as labels are measured
strictly after that hour.

Let i index tokens and t index hourly event time. Raw DEX trades j are
first aggregated into a token-hour observation. The VWAP price used for
outcome construction is:

\begin{equation}
 p_{i,t}=\frac{\sum_{j\in(i,t)} USD_j}{\sum_{j\in(i,t)} Q_j}.
\end{equation}

where USD\_\{j\} is the dollar value of token-side trade j and Q\_\{j\}
is the corresponding token amount. The token-hour feature vector
x\_\{i,t\} contains volume, buy volume, sell volume, transaction count,
unique wallets, pool count, project and protocol breadth, trade-size
statistics, and order-imbalance variables.

The event-measurement operator maps token-hour features into a tradable
event indicator:

\begin{equation}
 E_{i,t}=\mathbf{1}\{T_{i,t}=1 \;\land\; (V_{i,t}\ge v^* \lor I_{i,t}\ge i^* \lor A_{i,t}=1 \lor B_{i,t}=1)\}.
\end{equation}

where T\_\{i,t\} is the tradability screen, V\_\{i,t\} is dollar volume,
I\_\{i,t\} is directional order imbalance, A\_\{i,t\} is trader
attention, and B\_\{i,t\} is multi-pool market breadth. This definition
makes the measurement layer auditable: changing the volume, imbalance,
attention, or breadth thresholds changes E\_\{i,t\}, and those changes
are evaluated in the threshold-validation tables.

For each horizon h in \{1, 6, 24, 72\}, the forward return and binary
prediction target are:

\begin{equation}
 R_{i,t+h}=\frac{p_{i,t+h}}{p_{i,t}}-1,\qquad y^{h}_{i,t}=\mathbf{1}\{R_{i,t+h}>0\}.
\end{equation}

The expert-system classifier estimates a conditional probability using
only information available at time t:

\begin{equation}
 s^{h}_{i,t}=\Pr\left(y^{h}_{i,t}=1\mid x_{i,t},E_{i,t};\theta\right).
\end{equation}

The deployment operator ranks event rows by s\^{}\{h\}\_\{i,t\} and
releases only the top-k signals that also satisfy the tradability and
event-screening conditions:

\begin{equation}
 D^{h}_{t,k}=\operatorname{top\mbox{-}k}\left\{s^{h}_{i,t}: E_{i,t}=1 \land T_{i,t}=1\right\}.
\end{equation}

Equations (1)-(5) distinguish the paper from a generic return-prediction
exercise. MFAST-Chain is an expert-system workflow: it first constructs
a valid event object, then estimates a deployable probability, and
finally converts that probability into a ranked alert list.

\section{Data and event construction}\label{data-and-event-construction}

The data are constructed from Allium DEX trade records on Ethereum. Each
trade is decomposed into token-side observations for the sold and bought
asset, excluding ETH, WETH, USDC, USDT, DAI, and WBTC. Token-side trades
are aggregated to token-hour observations. VWAP price is calculated as
total side-dollar amount divided by total token amount within the
token-hour. Forward prices are matched at 1, 6, 24, and 72 hours after
the event hour, and forward returns are computed from the event-hour
VWAP.

The final merged dataset covers January 1, 2024 through January 31,
2026. It contains 551,288 tradable event observations, 1,907 token
addresses, and no duplicate token-hour rows. Each observation includes
trading volume, buy volume, sell volume, transaction count, unique
wallet count, liquidity-pool count, project count, protocol count,
average trade size, median trade size, order imbalance, event flags, and
forward returns.

Tradability is defined before return measurement. A token-hour must have
at least \$50,000 in volume, at least 10 transactions, at least 5 unique
wallets, and a non-missing VWAP price. Event rows are then retained when
the token-hour satisfies at least one of the main event screens: large
volume, directional imbalance, trader attention, or multi-pool activity.
This structure mirrors the measurement-first logic in which a measurement
layer is validated before predictive modeling.

\textbf{Table 1. MFAST-Chain sample summary.}

\begin{longtable}[]{@{}
  >{\raggedright\arraybackslash\hspace{0pt}}p{(\columnwidth - 2\tabcolsep) * \real{0.5000}}
  >{\raggedright\arraybackslash\hspace{0pt}}p{(\columnwidth - 2\tabcolsep) * \real{0.5000}}@{}}
\toprule\noalign{}
\begin{minipage}[b]{\linewidth}\raggedright
\textbf{Statistic}
\end{minipage} & \begin{minipage}[b]{\linewidth}\raggedright
\textbf{Value}
\end{minipage} \\
\midrule\noalign{}
\endhead
\bottomrule\noalign{}
\endlastfoot
Event rows & 551,288 \\
Unique token addresses & 1,907 \\
Unique token symbols & 1,791 \\
Sample start & 2024-01-01 \\
Sample end & 2026-01-31 23:00:00 \\
Duplicate token-hour rows & 0 \\
\end{longtable}

\emph{Note.} The unit of analysis is a tradable token-hour event
observation.

\textbf{Table 2. Event-flag coverage.}

\begin{longtable}[]{@{}
  >{\raggedright\arraybackslash\hspace{0pt}}p{(\columnwidth - 6\tabcolsep) * \real{0.2500}}
  >{\raggedright\arraybackslash\hspace{0pt}}p{(\columnwidth - 6\tabcolsep) * \real{0.2500}}
  >{\raggedright\arraybackslash\hspace{0pt}}p{(\columnwidth - 6\tabcolsep) * \real{0.2500}}
  >{\raggedright\arraybackslash\hspace{0pt}}p{(\columnwidth - 6\tabcolsep) * \real{0.2500}}@{}}
\toprule\noalign{}
\begin{minipage}[b]{\linewidth}\raggedright
\textbf{Event flag}
\end{minipage} & \begin{minipage}[b]{\linewidth}\raggedright
\textbf{Rows}
\end{minipage} & \begin{minipage}[b]{\linewidth}\raggedright
\textbf{Share}
\end{minipage} & \begin{minipage}[b]{\linewidth}\raggedright
\textbf{Unique assets}
\end{minipage} \\
\midrule\noalign{}
\endhead
\bottomrule\noalign{}
\endlastfoot
Tradable event & 551,288 & 100.0\% & 1,907 \\
multi pool activity & 519,197 & 94.2\% & 1,176 \\
large volume 100k & 411,032 & 74.6\% & 1,760 \\
large volume 500k & 159,884 & 29.0\% & 1,212 \\
large volume 1m & 91,373 & 16.6\% & 760 \\
directional imbalance & 69,203 & 12.6\% & 597 \\
trader attention & 57,502 & 10.4\% & 1,147 \\
\end{longtable}

\emph{Note.} Rows can satisfy multiple event flags, so counts are not
mutually exclusive.

\textbf{Table 3. Forward-return coverage and unconditional outcomes.}

\begin{longtable}[]{@{}
  >{\raggedright\arraybackslash\hspace{0pt}}p{(\columnwidth - 14\tabcolsep) * \real{0.1250}}
  >{\raggedright\arraybackslash\hspace{0pt}}p{(\columnwidth - 14\tabcolsep) * \real{0.1250}}
  >{\raggedright\arraybackslash\hspace{0pt}}p{(\columnwidth - 14\tabcolsep) * \real{0.1250}}
  >{\raggedright\arraybackslash\hspace{0pt}}p{(\columnwidth - 14\tabcolsep) * \real{0.1250}}
  >{\raggedright\arraybackslash\hspace{0pt}}p{(\columnwidth - 14\tabcolsep) * \real{0.1250}}
  >{\raggedright\arraybackslash\hspace{0pt}}p{(\columnwidth - 14\tabcolsep) * \real{0.1250}}
  >{\raggedright\arraybackslash\hspace{0pt}}p{(\columnwidth - 14\tabcolsep) * \real{0.1250}}
  >{\raggedright\arraybackslash\hspace{0pt}}p{(\columnwidth - 14\tabcolsep) * \real{0.1250}}@{}}
\toprule\noalign{}
\begin{minipage}[b]{\linewidth}\raggedright
\textbf{Horizon}
\end{minipage} & \begin{minipage}[b]{\linewidth}\raggedright
\textbf{Coverage}
\end{minipage} & \begin{minipage}[b]{\linewidth}\raggedright
\textbf{Raw mean}
\end{minipage} & \begin{minipage}[b]{\linewidth}\raggedright
\textbf{Winsorized\newline mean}
\end{minipage} & \begin{minipage}[b]{\linewidth}\raggedright
\textbf{Median}
\end{minipage} & \begin{minipage}[b]{\linewidth}\raggedright
\textbf{Positive\newline rate}
\end{minipage} & \begin{minipage}[b]{\linewidth}\raggedright
\textbf{P1}
\end{minipage} & \begin{minipage}[b]{\linewidth}\raggedright
\textbf{P99}
\end{minipage} \\
\midrule\noalign{}
\endhead
\bottomrule\noalign{}
\endlastfoot
1h & 99.6\% & 0.23\% & 0.09\% & 0.000\% & 48.6\% & -11.3\% & 13.9\% \\
6h & 98.9\% & 0.32\% & 0.10\% & 0.000\% & 47.9\% & -18.6\% & 23.3\% \\
24h & 98.7\% & 0.46\% & 0.06\% & -0.005\% & 46.6\% & -30.5\% & 41.6\% \\
72h & 98.2\% & 0.49\% & -0.24\% & -0.018\% & 45.4\% & -45.8\% &
63.4\% \\
\end{longtable}

\emph{Note.} Returns are computed from token-hour VWAP prices.
Winsorized\newline means clip the 1st and 99th percentiles to reduce the
influence of extreme token returns.

\textbf{Table 4. Event-validation results by event flag.}

\begin{longtable}[]{@{}
  >{\raggedright\arraybackslash\hspace{0pt}}p{(\columnwidth - 12\tabcolsep) * \real{0.1429}}
  >{\raggedright\arraybackslash\hspace{0pt}}p{(\columnwidth - 12\tabcolsep) * \real{0.1429}}
  >{\raggedright\arraybackslash\hspace{0pt}}p{(\columnwidth - 12\tabcolsep) * \real{0.1429}}
  >{\raggedright\arraybackslash\hspace{0pt}}p{(\columnwidth - 12\tabcolsep) * \real{0.1429}}
  >{\raggedright\arraybackslash\hspace{0pt}}p{(\columnwidth - 12\tabcolsep) * \real{0.1429}}
  >{\raggedright\arraybackslash\hspace{0pt}}p{(\columnwidth - 12\tabcolsep) * \real{0.1429}}
  >{\raggedright\arraybackslash\hspace{0pt}}p{(\columnwidth - 12\tabcolsep) * \real{0.1429}}@{}}
\toprule\noalign{}
\begin{minipage}[b]{\linewidth}\raggedright
\textbf{Event}
\end{minipage} & \begin{minipage}[b]{\linewidth}\raggedright
\textbf{Horizon}
\end{minipage} & \begin{minipage}[b]{\linewidth}\raggedright
\textbf{N}
\end{minipage} & \begin{minipage}[b]{\linewidth}\raggedright
\textbf{Winsorized\newline mean}
\end{minipage} & \begin{minipage}[b]{\linewidth}\raggedright
\textbf{Median}
\end{minipage} & \begin{minipage}[b]{\linewidth}\raggedright
\textbf{Positive\newline rate}
\end{minipage} & \begin{minipage}[b]{\linewidth}\raggedright
\textbf{p-value vs. other rows}
\end{minipage} \\
\midrule\noalign{}
\endhead
\bottomrule\noalign{}
\endlastfoot
large volume 500k & 1h & 159,884 & 0.03\% & 0.000\% & 48.4\% &
\textless0.001 \\
large volume 500k & 6h & 159,884 & 0.06\% & 0.000\% & 48.1\% &
\textless0.001 \\
large volume 500k & 24h & 159,884 & 0.02\% & 0.000\% & 47.4\% & 0.033 \\
large volume 500k & 72h & 159,884 & -0.21\% & 0.000\% & 47.3\% &
0.174 \\
directional imbalance & 1h & 69,203 & 0.05\% & 0.000\% & 48.5\% &
\textless0.001 \\
directional imbalance & 6h & 69,203 & 0.06\% & 0.000\% & 48.3\% &
\textless0.001 \\
directional imbalance & 24h & 69,203 & 0.06\% & -0.000\% & 47.9\% &
0.789 \\
directional imbalance & 72h & 69,203 & -0.10\% & -0.003\% & 46.9\% &
\textless0.001 \\
trader attention & 1h & 57,502 & 0.61\% & 0.000\% & 49.6\% &
\textless0.001 \\
trader attention & 6h & 57,502 & 0.58\% & -0.000\% & 48.2\% &
\textless0.001 \\
trader attention & 24h & 57,502 & 0.63\% & -0.085\% & 44.5\% &
\textless0.001 \\
trader attention & 72h & 57,502 & -0.99\% & -0.328\% & 41.1\% &
\textless0.001 \\
multi pool activity & 1h & 519,197 & 0.08\% & 0.000\% & 48.6\% &
0.176 \\
multi pool activity & 6h & 519,197 & 0.10\% & 0.000\% & 48.0\% &
0.739 \\
multi pool activity & 24h & 519,197 & 0.09\% & -0.003\% & 46.8\% &
0.598 \\
multi pool activity & 72h & 519,197 & -0.11\% & -0.015\% & 45.7\% &
0.009 \\
\end{longtable}

\emph{Note.} Each event flag is compared against rows that do not
satisfy that flag using winsorized returns. Trader-attention events show
the strongest short-horizon return profile but reverse by 72 hours.

\textbf{Table 5. Chronological prediction results.}

\begin{longtable}[]{@{}
  >{\raggedright\arraybackslash\hspace{0pt}}p{(\columnwidth - 12\tabcolsep) * \real{0.1429}}
  >{\raggedright\arraybackslash\hspace{0pt}}p{(\columnwidth - 12\tabcolsep) * \real{0.1429}}
  >{\raggedright\arraybackslash\hspace{0pt}}p{(\columnwidth - 12\tabcolsep) * \real{0.1429}}
  >{\raggedright\arraybackslash\hspace{0pt}}p{(\columnwidth - 12\tabcolsep) * \real{0.1429}}
  >{\raggedright\arraybackslash\hspace{0pt}}p{(\columnwidth - 12\tabcolsep) * \real{0.1429}}
  >{\raggedright\arraybackslash\hspace{0pt}}p{(\columnwidth - 12\tabcolsep) * \real{0.1429}}
  >{\raggedright\arraybackslash\hspace{0pt}}p{(\columnwidth - 12\tabcolsep) * \real{0.1429}}@{}}
\toprule\noalign{}
\begin{minipage}[b]{\linewidth}\raggedright
\textbf{Model}
\end{minipage} & \begin{minipage}[b]{\linewidth}\raggedright
\textbf{Horizon}
\end{minipage} & \begin{minipage}[b]{\linewidth}\raggedright
\textbf{N test}
\end{minipage} & \begin{minipage}[b]{\linewidth}\raggedright
\textbf{Positive\newline rate}
\end{minipage} & \begin{minipage}[b]{\linewidth}\raggedright
\textbf{AUC}
\end{minipage} & \begin{minipage}[b]{\linewidth}\raggedright
\textbf{Accuracy}
\end{minipage} & \begin{minipage}[b]{\linewidth}\raggedright
\textbf{F1}
\end{minipage} \\
\midrule\noalign{}
\endhead
\bottomrule\noalign{}
\endlastfoot
Order-imbalance & 1h & 287,319 & 48.0\% & 0.502 & 0.504 & 0.428 \\
Signed-buy-pressure & 1h & 287,319 & 48.0\% & 0.693 & 0.667 &
0.657 \\
MFAST-Chain logistic & 1h & 287,319 & 48.0\% & 0.687 &
0.656 & 0.645 \\
Order-imbalance & 6h & 285,675 & 47.9\% & 0.504 & 0.507 & 0.431 \\
Signed-buy-pressure & 6h & 285,675 & 47.9\% & 0.593 & 0.578 &
0.565 \\
MFAST-Chain logistic & 6h & 285,675 & 47.9\% & 0.588 &
0.570 & 0.553 \\
Order-imbalance & 24h & 285,027 & 46.6\% & 0.508 & 0.513 & 0.430 \\
Signed-buy-pressure & 24h & 285,027 & 46.6\% & 0.554 & 0.545 &
0.525 \\
MFAST-Chain logistic & 24h & 285,027 & 46.6\% & 0.544 &
0.539 & 0.454 \\
Order-imbalance & 72h & 283,849 & 45.4\% & 0.508 & 0.515 & 0.425 \\
Signed-buy-pressure & 72h & 283,849 & 45.4\% & 0.536 & 0.529 &
0.502 \\
MFAST-Chain logistic & 72h & 283,849 & 45.4\% & 0.526 &
0.514 & 0.519 \\
\end{longtable}

\emph{Note.} Training uses observations before January 1, 2025. Testing
uses observations from January 2025 through January 2026.

\textbf{Table 6. Expanding monthly walk-forward validation.}

\begin{longtable}[]{@{}
  >{\raggedright\arraybackslash\hspace{0pt}}p{(\columnwidth - 10\tabcolsep) * \real{0.1667}}
  >{\raggedright\arraybackslash\hspace{0pt}}p{(\columnwidth - 10\tabcolsep) * \real{0.1667}}
  >{\raggedright\arraybackslash\hspace{0pt}}p{(\columnwidth - 10\tabcolsep) * \real{0.1667}}
  >{\raggedright\arraybackslash\hspace{0pt}}p{(\columnwidth - 10\tabcolsep) * \real{0.1667}}
  >{\raggedright\arraybackslash\hspace{0pt}}p{(\columnwidth - 10\tabcolsep) * \real{0.1667}}
  >{\raggedright\arraybackslash\hspace{0pt}}p{(\columnwidth - 10\tabcolsep) * \real{0.1667}}@{}}
\toprule\noalign{}
\begin{minipage}[b]{\linewidth}\raggedright
\textbf{Horizon}
\end{minipage} & \begin{minipage}[b]{\linewidth}\raggedright
\textbf{Folds}
\end{minipage} & \begin{minipage}[b]{\linewidth}\raggedright
\textbf{Mean AUC}
\end{minipage} & \begin{minipage}[b]{\linewidth}\raggedright
\textbf{Median AUC}
\end{minipage} & \begin{minipage}[b]{\linewidth}\raggedright
\textbf{Mean accuracy}
\end{minipage} & \begin{minipage}[b]{\linewidth}\raggedright
\textbf{Mean F1}
\end{minipage} \\
\midrule\noalign{}
\endhead
\bottomrule\noalign{}
\endlastfoot
1h & 19 & 0.679 & 0.672 & 0.641 & 0.631 \\
6h & 19 & 0.578 & 0.578 & 0.558 & 0.544 \\
\end{longtable}

\emph{Note.} Each fold trains on prior months and tests on the next
month. The training sample is capped for computational efficiency; the
test month is not sampled.

\textbf{Table 7. Threshold-sensitivity examples with at least 1,000
events.}

\begin{longtable}[]{@{}
  >{\raggedright\arraybackslash\hspace{0pt}}p{(\columnwidth - 14\tabcolsep) * \real{0.1250}}
  >{\raggedright\arraybackslash\hspace{0pt}}p{(\columnwidth - 14\tabcolsep) * \real{0.1250}}
  >{\raggedright\arraybackslash\hspace{0pt}}p{(\columnwidth - 14\tabcolsep) * \real{0.1250}}
  >{\raggedright\arraybackslash\hspace{0pt}}p{(\columnwidth - 14\tabcolsep) * \real{0.1250}}
  >{\raggedright\arraybackslash\hspace{0pt}}p{(\columnwidth - 14\tabcolsep) * \real{0.1250}}
  >{\raggedright\arraybackslash\hspace{0pt}}p{(\columnwidth - 14\tabcolsep) * \real{0.1250}}
  >{\raggedright\arraybackslash\hspace{0pt}}p{(\columnwidth - 14\tabcolsep) * \real{0.1250}}
  >{\raggedright\arraybackslash\hspace{0pt}}p{(\columnwidth - 14\tabcolsep) * \real{0.1250}}@{}}
\toprule\noalign{}
\begin{minipage}[b]{\linewidth}\raggedright
\textbf{Rule}
\end{minipage} & \begin{minipage}[b]{\linewidth}\raggedright
\textbf{N}
\end{minipage} & \begin{minipage}[b]{\linewidth}\raggedright
\textbf{Assets}
\end{minipage} & \begin{minipage}[b]{\linewidth}\raggedright
\textbf{1h mean}
\end{minipage} & \begin{minipage}[b]{\linewidth}\raggedright
\textbf{6h mean}
\end{minipage} & \begin{minipage}[b]{\linewidth}\raggedright
\textbf{24h mean}
\end{minipage} & \begin{minipage}[b]{\linewidth}\raggedright
\textbf{72h mean}
\end{minipage} & \begin{minipage}[b]{\linewidth}\raggedright
\textbf{1h positive}
\end{minipage} \\
\midrule\noalign{}
\endhead
\bottomrule\noalign{}
\endlastfoot
V100k-I0.6-T100-W10 & 6,263 & 191 & 0.43\% & 0.41\% & 0.09\% & -0.49\% &
52.1\% \\
V100k-I0.6-T100-W25 & 3,994 & 107 & 0.31\% & 0.30\% & 0.06\% & -0.82\% &
52.2\% \\
V100k-I0.6-T50-W10 & 24,573 & 338 & 0.28\% & 0.27\% & 0.08\% & -0.29\% &
50.7\% \\
V1000k-I0.6-T100-W25 & 1,357 & 44 & 0.27\% & 0.30\% & 0.09\% & -0.63\% &
52.3\% \\
V100k-I0.8-T100-W10 & 3,039 & 112 & 0.24\% & 0.27\% & 0.14\% & -0.63\% &
50.3\% \\
V500k-I0.6-T100-W10 & 3,683 & 109 & 0.23\% & 0.19\% & -0.08\% & -0.45\%
& 50.9\% \\
V1000k-I0.6-T100-W10 & 1,928 & 78 & 0.23\% & 0.29\% & -0.02\% & -0.33\%
& 52.5\% \\
V100k-I0.6-T50-W25 & 6,735 & 132 & 0.20\% & 0.19\% & -0.06\% & -0.76\% &
50.0\% \\
\end{longtable}

\emph{Note.} Rules combine volume, imbalance, transaction count, and
wallet-participation thresholds. The best short-horizon rules are narrow
and decay by 72 hours.

\subsection{Threshold optimization and event-measurement validation}\label{threshold-optimization-and-event-measurement-validation}

The event definition is treated as an object of empirical validation rather than a fixed preprocessing choice.
The threshold search evaluates whether candidate rules are too broad,
too narrow, or useful for prediction. The main criterion is not the
largest raw return, because very narrow rules can be dominated by a
small number of outliers. Instead, the selected rule must have
sufficient event coverage, sufficient asset coverage, positive
short-horizon winsorized returns, and visible decay at longer horizons.
This procedure makes the measurement layer falsifiable before the
machine-learning comparison begins.

\textbf{Table 8. Threshold-selection audit for high-conviction on-chain
event rules.}

\begin{longtable}[]{@{}
  >{\raggedright\arraybackslash\hspace{0pt}}p{(\columnwidth - 14\tabcolsep) * \real{0.2200}}
  >{\centering\arraybackslash\hspace{0pt}}p{(\columnwidth - 14\tabcolsep) * \real{0.0900}}
  >{\centering\arraybackslash\hspace{0pt}}p{(\columnwidth - 14\tabcolsep) * \real{0.0900}}
  >{\centering\arraybackslash\hspace{0pt}}p{(\columnwidth - 14\tabcolsep) * \real{0.0900}}
  >{\centering\arraybackslash\hspace{0pt}}p{(\columnwidth - 14\tabcolsep) * \real{0.0900}}
  >{\centering\arraybackslash\hspace{0pt}}p{(\columnwidth - 14\tabcolsep) * \real{0.0900}}
  >{\centering\arraybackslash\hspace{0pt}}p{(\columnwidth - 14\tabcolsep) * \real{0.0900}}
  >{\raggedright\arraybackslash\hspace{0pt}}p{(\columnwidth - 14\tabcolsep) * \real{0.2400}}@{}}
\toprule\noalign{}
\begin{minipage}[b]{\linewidth}\raggedright
\textbf{Candidate\newline rule}
\end{minipage} & \begin{minipage}[b]{\linewidth}\raggedright
\textbf{Events}
\end{minipage} & \begin{minipage}[b]{\linewidth}\raggedright
\textbf{Assets}
\end{minipage} & \begin{minipage}[b]{\linewidth}\raggedright
\textbf{1h mean}
\end{minipage} & \begin{minipage}[b]{\linewidth}\raggedright
\textbf{6h mean}
\end{minipage} & \begin{minipage}[b]{\linewidth}\raggedright
\textbf{24h mean}
\end{minipage} & \begin{minipage}[b]{\linewidth}\raggedright
\textbf{72h mean}
\end{minipage} & \begin{minipage}[b]{\linewidth}\raggedright
\textbf{Decision}
\end{minipage} \\
\midrule\noalign{}
\endhead
\bottomrule\noalign{}
\endlastfoot
Vol \textgreater= \$100k; imb \textgreater= 0.60; tx \textgreater= 50;
wallets \textgreater= 10 & 24,573 & 338 & 0.28\% & 0.27\% & 0.08\% &
-0.29\% & Main\newline high-conviction rule \\
Vol \textgreater= \$100k; imb \textgreater= 0.60; tx \textgreater= 25;
wallets \textgreater= 10 & 51,969 & 446 & 0.18\% & 0.18\% & 0.09\% &
-0.13\% & Higher-coverage\newline variant \\
Vol \textgreater= \$100k; imb \textgreater= 0.80; tx \textgreater= 50;
wallets \textgreater= 10 & 12,438 & 229 & 0.17\% & 0.16\% & 0.04\% &
-0.28\% & Stricter imbalance\newline variant \\
Vol \textgreater= \$500k; imb \textgreater= 0.60; tx \textgreater= 50;
wallets \textgreater= 10 & 10,649 & 172 & 0.15\% & 0.14\% & 0.02\% &
-0.13\% & High-volume\newline robustness \\
Vol \textgreater= \$100k; imb \textgreater= 0.80; tx \textgreater= 25;
wallets \textgreater= 10 & 27,203 & 345 & 0.11\% & 0.11\% & 0.02\% &
-0.21\% & Imbalance/coverage\newline variant \\
\end{longtable}

Note. Means are winsorized at the 1st and 99th percentiles. The selected
main rule balances signal strength and sample coverage: volume at least
\$100,000, order imbalance at least 0.60, at least 50 transactions, and
at least 10 unique wallets in the event hour.

The validation results also show why individual event flags should not
be interpreted mechanically. Trader attention is the strongest
stand-alone flag at the 1-hour and 6-hour horizons. Large-volume and
multi-pool flags are useful as eligibility and market-depth screens, but
they do not by themselves define the most informative event. Directional
imbalance also becomes more useful when combined with minimum volume,
transaction-count, and wallet-participation thresholds. The paper
therefore uses broad event flags to describe the sample and uses the
high-conviction threshold rule as a robustness and deployment screen. Appendix Table A1 reports the retained threshold-search rules that support this measurement audit.

\textbf{Table 9. Event-measurement validation for main event
components.}

\begin{longtable}[]{@{}
  >{\raggedright\arraybackslash\hspace{0pt}}p{(\columnwidth - 14\tabcolsep) * \real{0.1250}}
  >{\raggedright\arraybackslash\hspace{0pt}}p{(\columnwidth - 14\tabcolsep) * \real{0.1250}}
  >{\raggedright\arraybackslash\hspace{0pt}}p{(\columnwidth - 14\tabcolsep) * \real{0.1250}}
  >{\raggedright\arraybackslash\hspace{0pt}}p{(\columnwidth - 14\tabcolsep) * \real{0.1250}}
  >{\raggedright\arraybackslash\hspace{0pt}}p{(\columnwidth - 14\tabcolsep) * \real{0.1250}}
  >{\raggedright\arraybackslash\hspace{0pt}}p{(\columnwidth - 14\tabcolsep) * \real{0.1250}}
  >{\raggedright\arraybackslash\hspace{0pt}}p{(\columnwidth - 14\tabcolsep) * \real{0.1250}}
  >{\raggedright\arraybackslash\hspace{0pt}}p{(\columnwidth - 14\tabcolsep) * \real{0.1250}}@{}}
\toprule\noalign{}
\begin{minipage}[b]{\linewidth}\raggedright
\textbf{Event component}
\end{minipage} & \begin{minipage}[b]{\linewidth}\raggedright
\textbf{Horizon}
\end{minipage} & \begin{minipage}[b]{\linewidth}\raggedright
\textbf{Events}
\end{minipage} & \begin{minipage}[b]{\linewidth}\raggedright
\textbf{Coverage}
\end{minipage} & \begin{minipage}[b]{\linewidth}\raggedright
\textbf{Mean\newline return}
\end{minipage} & \begin{minipage}[b]{\linewidth}\raggedright
\textbf{Positive\newline rate}
\end{minipage} & \begin{minipage}[b]{\linewidth}\raggedright
\textbf{p-value}
\end{minipage} & \begin{minipage}[b]{\linewidth}\raggedright
\textbf{Use in system}
\end{minipage} \\
\midrule\noalign{}
\endhead
\bottomrule\noalign{}
\endlastfoot
Trader attention & 1h & 57,502 & 99.9\% & 0.61\% & 49.6\% &
\textless0.001 & Strong signal \\
Trader attention & 6h & 57,502 & 99.7\% & 0.58\% & 48.2\% &
\textless0.001 & Strong signal \\
Large volume \textgreater= \$100k & 1h & 411,032 & 99.6\% & 0.09\% &
48.7\% & 0.791 & Needs combination \\
Large volume \textgreater= \$100k & 6h & 411,032 & 99.1\% & 0.09\% &
48.1\% & 0.879 & Needs combination \\
Directional imbalance & 1h & 69,203 & 99.6\% & 0.05\% & 48.5\% &
\textless0.001 & Needs combination \\
Directional imbalance & 6h & 69,203 & 99.1\% & 0.06\% & 48.3\% &
\textless0.001 & Needs combination \\
Multi-pool activity & 1h & 519,197 & 99.6\% & 0.08\% & 48.6\% & 0.176 &
Eligibility / breadth \\
Multi-pool activity & 6h & 519,197 & 99.0\% & 0.10\% & 48.0\% & 0.739 &
Eligibility / breadth \\
\end{longtable}

Note. p-values compare event-component rows with other tradable event
rows in the panel. The table motivates using trader attention as a
predictive feature and treating volume and multi-pool activity as
tradability or market-depth conditions unless they are combined with
imbalance and participation thresholds.

\textbf{Table 10. Largest standardized logistic coefficients.}

\begin{longtable}[]{@{}
  >{\raggedright\arraybackslash\hspace{0pt}}p{(\columnwidth - 6\tabcolsep) * \real{0.2500}}
  >{\raggedright\arraybackslash\hspace{0pt}}p{(\columnwidth - 6\tabcolsep) * \real{0.2500}}
  >{\raggedright\arraybackslash\hspace{0pt}}p{(\columnwidth - 6\tabcolsep) * \real{0.2500}}
  >{\raggedright\arraybackslash\hspace{0pt}}p{(\columnwidth - 6\tabcolsep) * \real{0.2500}}@{}}
\toprule\noalign{}
\begin{minipage}[b]{\linewidth}\raggedright
\textbf{Horizon}
\end{minipage} & \begin{minipage}[b]{\linewidth}\raggedright
\textbf{Feature}
\end{minipage} & \begin{minipage}[b]{\linewidth}\raggedright
\textbf{Coefficient}
\end{minipage} & \begin{minipage}[b]{\linewidth}\raggedright
\textbf{Abs. coefficient}
\end{minipage} \\
\midrule\noalign{}
\endhead
\bottomrule\noalign{}
\endlastfoot
1h & signed buy pressure & 0.791 & 0.791 \\
1h & large volume tier & 0.070 & 0.070 \\
1h & event large volume 1m & 0.066 & 0.066 \\
1h & log tx count & 0.064 & 0.064 \\
1h & log volume usd & -0.064 & 0.064 \\
1h & event large volume 500k & 0.063 & 0.063 \\
1h & event multi pool activity & 0.046 & 0.046 \\
1h & log median trade size usd & 0.046 & 0.046 \\
6h & signed buy pressure & 0.418 & 0.418 \\
6h & log avg trade size usd & -0.101 & 0.101 \\
6h & log volume usd & 0.056 & 0.056 \\
6h & event large volume 1m & 0.051 & 0.051 \\
6h & order imbalance & 0.049 & 0.049 \\
6h & abs buy pressure & 0.049 & 0.049 \\
6h & log median trade size usd & 0.047 & 0.047 \\
6h & large volume tier & 0.044 & 0.044 \\
\end{longtable}

\emph{Note.} The 1-hour model is dominated by signed buy pressure,
confirming that directionality is the core short-horizon signal.

\begin{figure}[!htbp]
\centering
\includegraphics[width=\linewidth]{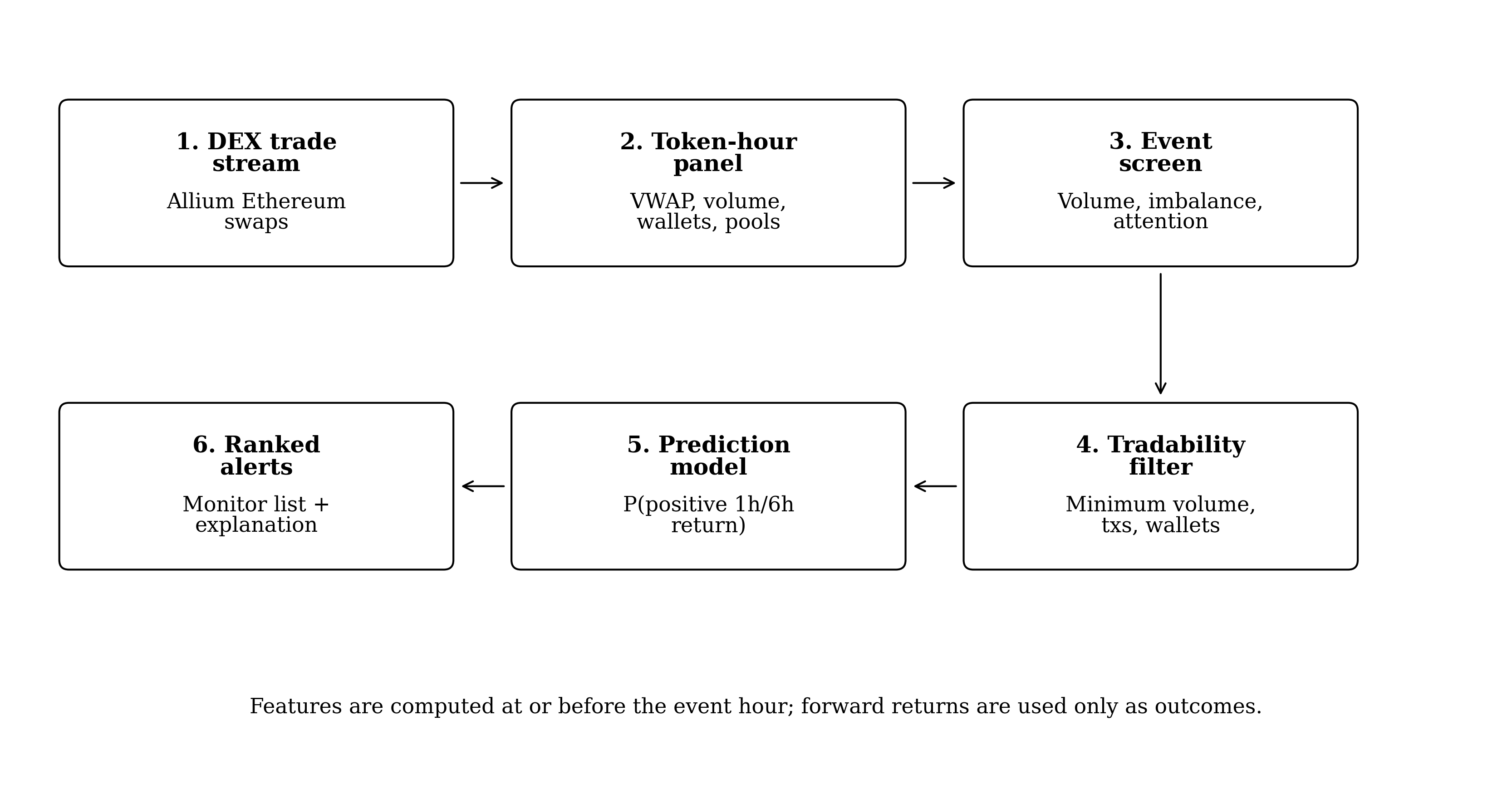}
\caption{MFAST-Chain expert-system workflow from raw DEX trades to ranked alerts.}
\label{fig:workflow}
\end{figure}

\begin{figure}[!htbp]
\centering
\includegraphics[width=0.95\linewidth]{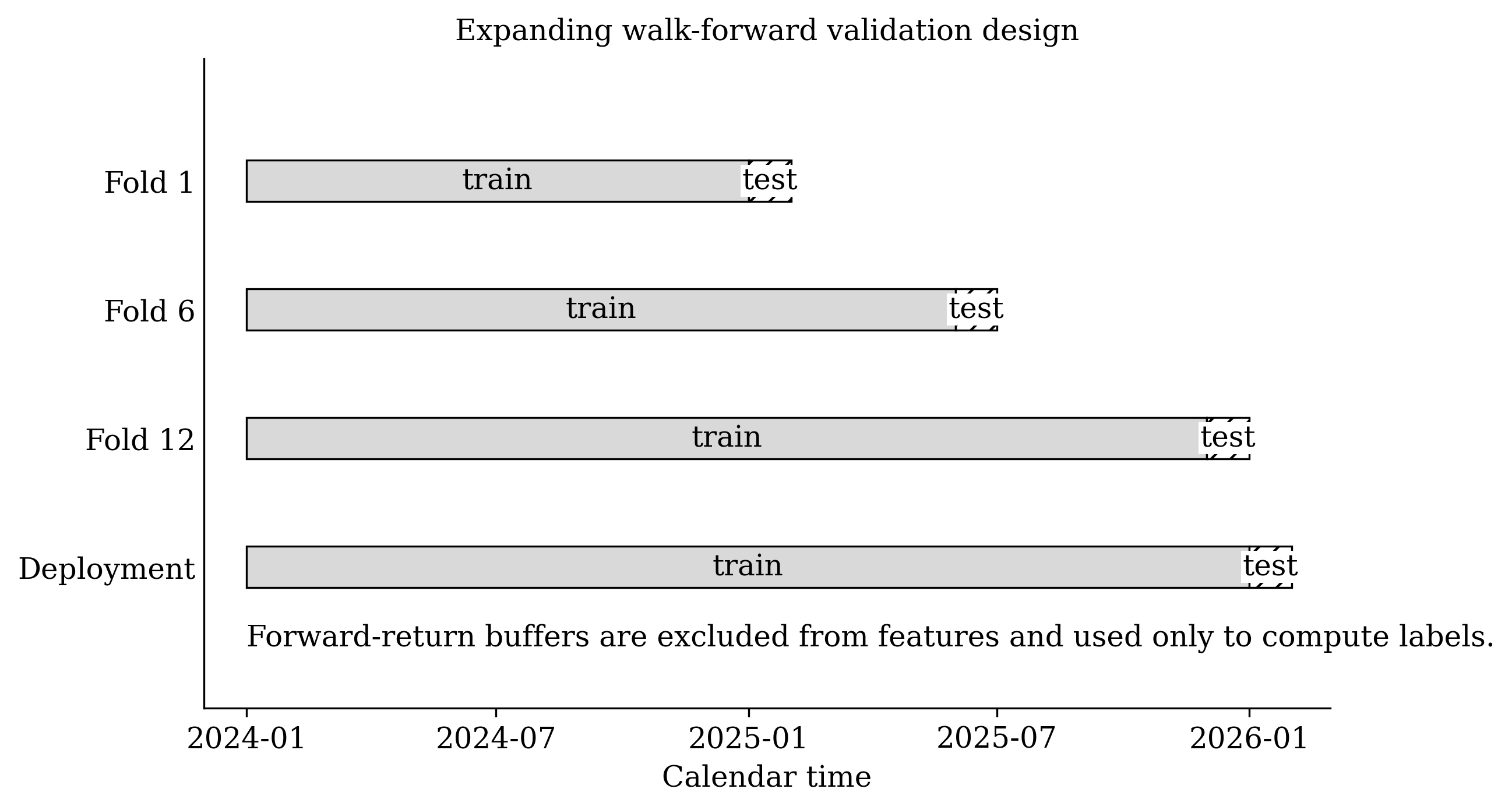}
\caption{Expanding walk-forward validation design. Training windows expand over time, while the held-out month is never used to construct features.}
\label{fig:walkforward}
\end{figure}

\begin{figure}[!htbp]
\centering
\includegraphics[width=0.95\linewidth]{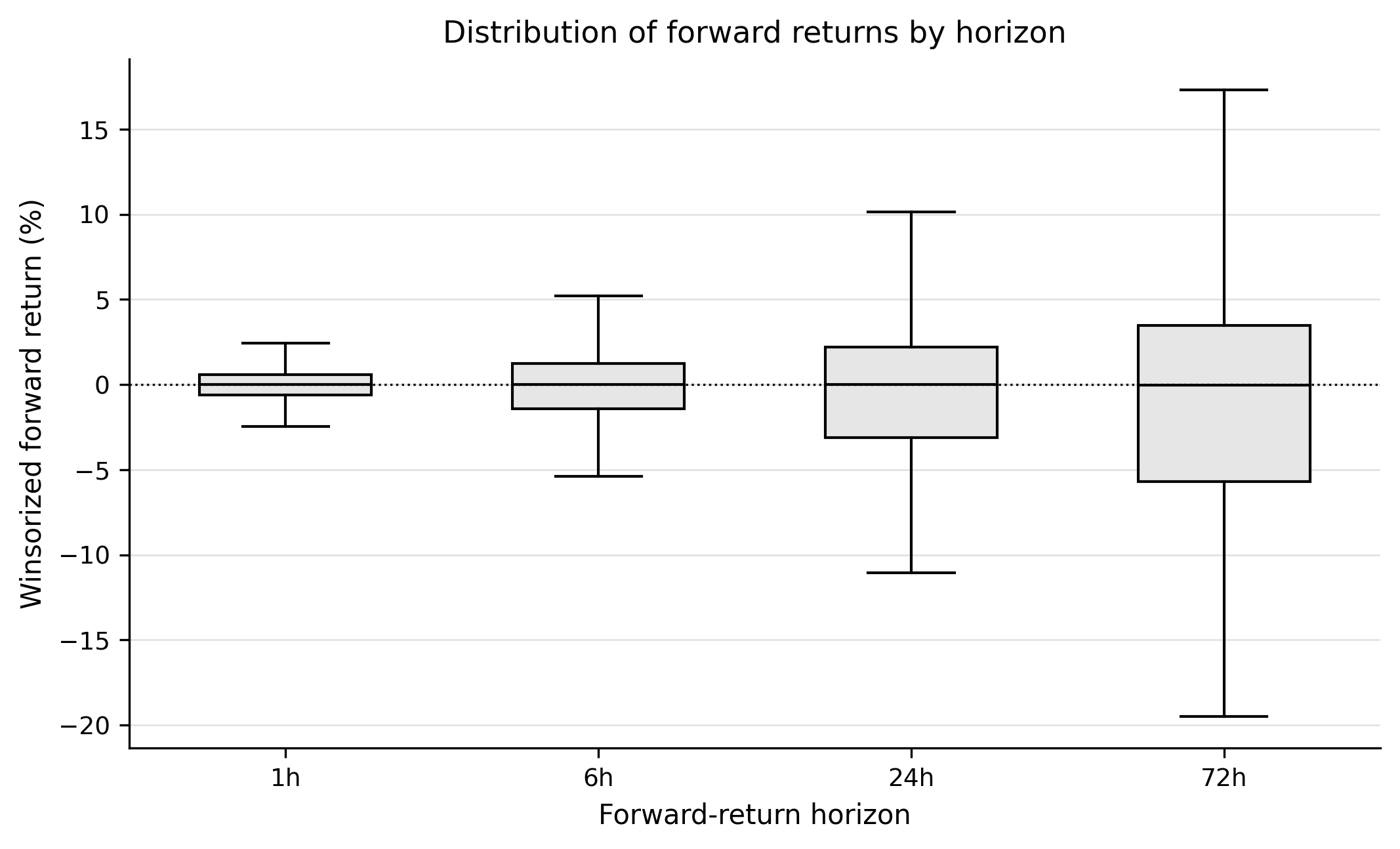}
\caption{Distribution of winsorized forward returns by prediction horizon. The box-plot format is used because token-hour returns are heavy-tailed.}
\label{fig:return-distribution}
\end{figure}

\begin{figure}[!htbp]
\centering
\includegraphics[width=0.92\linewidth]{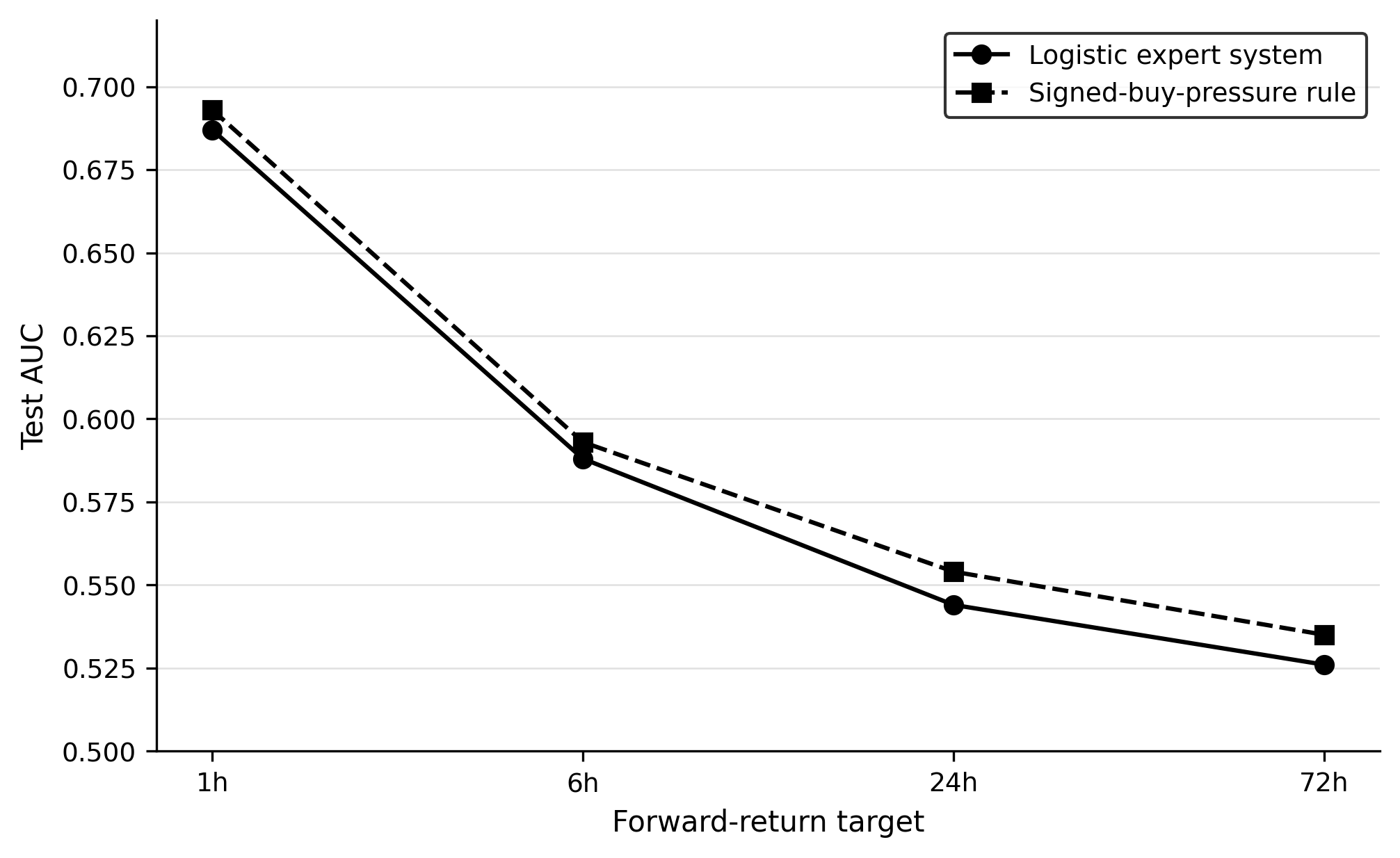}
\caption{Chronological test AUC by prediction horizon. Predictive value is strongest at 1-hour and decays at longer horizons.}
\label{fig:auc-horizon}
\end{figure}

\section{Evaluation design}\label{evaluation-design}

The empirical evaluation proceeds in four stages. First, the paper
reports coverage and descriptive diagnostics for the event-return panel.
Second, it validates event flags by comparing forward returns for rows
satisfying each flag against rows that do not. Third, it estimates
chronological prediction models in which the training period ends on
December 31, 2024 and the test period begins on January 1, 2025. Fourth,
it conducts expanding monthly walk-forward tests for the 1-hour and
6-hour horizons.

The main predictive target equals one when the corresponding forward
return is positive. The system uses observable event and market-friction
features: large-volume flags, directional-imbalance flag,
trader-attention flag, multi-pool activity flag, log volume, log
transaction count, log unique wallets, log pool count, log project and
protocol breadth, log trade size, order imbalance, signed buy pressure,
absolute buy pressure, and volume tier. The main classifier is a
regularized logistic expert-system model. This choice is deliberate: it
is transparent, fast enough for deployment, and interpretable through
standardized coefficients.

The evaluation separates the main interpretable expert-system model from a model-family
audit. The audit compares regularized logistic regression, LASSO-style
sparse logistic classification, random forest, XGBoost, and a small
multilayer perceptron under the same chronological train-test split (Breiman, 2001; Chen and Guestrin, 2016). It
reports not only AUC, accuracy, and F1, but also sensitivity,
specificity, and balanced accuracy so that the reader can see whether a
model is merely predicting the dominant class or learning a useful
decision boundary. The full-sample logistic and walk-forward results
remain the main estimates; the model-family audit is used to show that
the short-horizon signal is not an artifact of a single classifier. Appendix Table C1 reports the compact tuning and implementation settings used for this model-family audit.

The nonlinear audit is complemented with an explainable-AI layer.
The manuscript uses SHAP values, consistent with model-explanation and explainable-AI diagnostics, to interpret the best-performing nonlinear classifier rather than
treating it as a black box. SHAP decomposes the fitted XGBoost
prediction into feature-level contributions, allowing the paper to
distinguish variables that identify event eligibility from variables
that actually move the predicted probability of a positive short-horizon
return. The SHAP estimates are used as explanatory diagnostics, not as
causal effects, because they describe how the trained model uses
observable event, tradability, and market-state variables within the prediction
task (Ribeiro, Singh, and Guestrin, 2016; Lundberg and Lee, 2017; Arrieta et al., 2020).

\subsection{Performance metrics, walk-forward design, and leakage controls}\label{performance-metrics-walk-forward-design-and-leakage-controls}

Sensitivity, specificity, accuracy, balanced accuracy, F1, and AUC are reported because classification balance matters when events are not evenly distributed. For each horizon, true
positives are positive-return token-hours correctly classified as
positive, false negatives are positive-return token-hours classified as
negative, true negatives are negative-return token-hours correctly
classified as negative, and false positives are negative-return
token-hours classified as positive.

\begin{align}
\mathrm{Sensitivity} &= \frac{TP}{TP+FN}, & \mathrm{Specificity} &= \frac{TN}{TN+FP}, \\\\
\mathrm{Accuracy} &= \frac{TP+TN}{TP+TN+FP+FN}, & \mathrm{Balanced\ Accuracy} &= \frac{\mathrm{Sensitivity}+\mathrm{Specificity}}{2}.
\end{align}

AUC is reported because it evaluates ranking quality across thresholds
rather than at one arbitrary cutoff. F1 is reported because deployment
users care about the precision-recall trade-off in top-ranked alerts.

The walk-forward design is expanding rather than shuffled. A model
trained through month m predicts month m+1. The training sample may be
capped for computational efficiency, but the test month is never
sampled. This design avoids the common time-series error in which future
market states indirectly inform earlier predictions.

The construction also separates data-window extension from information
leakage. The Allium extraction includes a short post-period buffer only
to measure forward returns for end-of-month events. The features used by
the classifier are computed from event-hour activity only; the 1-hour,
6-hour, 24-hour, and 72-hour prices are used only after prediction as
outcomes.

\section{Results}\label{results}

The data quality checks support the event-return design. The sample
contains no duplicate token-hour rows, and return coverage ranges from
99.6\% for 1-hour returns to 98.2\% for 72-hour returns. This coverage
is important because the expert system is evaluated on actual forward
outcomes rather than on a sparse or selectively observed subset of event
rows.

Unconditional returns show short-horizon usefulness and longer-horizon
decay. Winsorized\newline mean returns equal 0.086\% at 1 hour and 0.095\% at 6
hours, decline to 0.059\% at 24 hours, and become -0.240\% at 72 hours.
The positive-return rate also declines from 48.6\% at 1 hour to 45.4\%
at 72 hours. These results suggest that on-chain event signals are
short-lived and should be evaluated as intraday decision-support signals
rather than as long-horizon investment signals.

The event-validation analysis shows that not all activity screens carry
the same information. Large volume by itself is not the strongest
signal. Trader-attention events generate the largest short-horizon
winsorized returns: 0.608\% at 1 hour, 0.580\% at 6 hours, and 0.631\%
at 24 hours, but they reverse to -0.995\% at 72 hours.
Directional-imbalance events are weaker but remain economically
interpretable. Multi-pool activity is too broad to be treated as the
primary event because it covers approximately 94\% of observations; it
is better interpreted as a market-depth condition.

The chronological prediction results support the expert-system
interpretation. The MFAST-Chain logistic model predicts positive 1-hour
returns with AUC 0.687, accuracy 0.656, and F1 0.645 on the 2025-2026
test period. The 6-hour target is weaker but remains above chance, with
AUC 0.588 and accuracy 0.570. The 24-hour and 72-hour targets are
substantially weaker. This horizon pattern aligns with the return
diagnostics and suggests that the system should be positioned as a
short-horizon event-trading expert system.

The model-family audit strengthens this interpretation. Across the same
chronological design, nonlinear models perform best at the 1-hour
horizon: XGBoost reaches AUC 0.736 and balanced accuracy 0.668, while
random forest reaches AUC 0.725 and balanced accuracy 0.667. The 6-hour
task remains weaker across all model families, but XGBoost still
provides the highest AUC at 0.612. The classification-balance metrics
matter because a profitable expert system cannot simply classify most
observations as one class. The best 1-hour models retain both
sensitivity and specificity near or above 0.64, whereas the 6-hour
models show lower and more uneven classification balance. This pattern
is consistent with the paper\textquotesingle s central claim that
MFAST-Chain is primarily a short-horizon decision-support system.

\textbf{Table 11. Model-family comparison under chronological train-test
evaluation.}

\begin{longtable}[]{@{}
  >{\raggedright\arraybackslash\hspace{0pt}}p{(\columnwidth - 14\tabcolsep) * \real{0.1250}}
  >{\raggedright\arraybackslash\hspace{0pt}}p{(\columnwidth - 14\tabcolsep) * \real{0.1250}}
  >{\raggedright\arraybackslash\hspace{0pt}}p{(\columnwidth - 14\tabcolsep) * \real{0.1250}}
  >{\raggedright\arraybackslash\hspace{0pt}}p{(\columnwidth - 14\tabcolsep) * \real{0.1250}}
  >{\raggedright\arraybackslash\hspace{0pt}}p{(\columnwidth - 14\tabcolsep) * \real{0.1250}}
  >{\raggedright\arraybackslash\hspace{0pt}}p{(\columnwidth - 14\tabcolsep) * \real{0.1250}}
  >{\raggedright\arraybackslash\hspace{0pt}}p{(\columnwidth - 14\tabcolsep) * \real{0.1250}}
  >{\raggedright\arraybackslash\hspace{0pt}}p{(\columnwidth - 14\tabcolsep) * \real{0.1250}}@{}}
\toprule\noalign{}
\begin{minipage}[b]{\linewidth}\raggedright
\textbf{Target}
\end{minipage} & \begin{minipage}[b]{\linewidth}\raggedright
\textbf{Model}
\end{minipage} & \begin{minipage}[b]{\linewidth}\raggedright
\textbf{AUC}
\end{minipage} & \begin{minipage}[b]{\linewidth}\raggedright
\textbf{Acc.}
\end{minipage} & \begin{minipage}[b]{\linewidth}\raggedright
\textbf{Sens.}
\end{minipage} & \begin{minipage}[b]{\linewidth}\raggedright
\textbf{Spec.}
\end{minipage} & \begin{minipage}[b]{\linewidth}\raggedright
\textbf{Bal. acc.}
\end{minipage} & \begin{minipage}[b]{\linewidth}\raggedright
\textbf{F1}
\end{minipage} \\
\midrule\noalign{}
\endhead
\bottomrule\noalign{}
\endlastfoot
1h & Logistic (L2) & 0.693 & 0.666 & 0.618 & 0.711 & 0.664 & 0.639 \\
1h & LASSO logistic (L1) & 0.687 & 0.655 & 0.613 & 0.693 & 0.653 &
0.630 \\
1h & Random forest & 0.725 & 0.668 & 0.650 & 0.685 & 0.667 & 0.652 \\
1h & XGBoost & 0.736 & 0.669 & 0.643 & 0.693 & 0.668 & 0.651 \\
1h & MLP & 0.722 & 0.660 & 0.665 & 0.656 & 0.660 & 0.652 \\
6h & Logistic (L2) & 0.594 & 0.581 & 0.488 & 0.666 & 0.577 & 0.527 \\
6h & LASSO logistic (L1) & 0.591 & 0.574 & 0.559 & 0.588 & 0.574 &
0.557 \\
6h & Random forest & 0.603 & 0.581 & 0.529 & 0.628 & 0.579 & 0.547 \\
6h & XGBoost & 0.612 & 0.585 & 0.499 & 0.665 & 0.582 & 0.536 \\
6h & MLP & 0.583 & 0.562 & 0.575 & 0.550 & 0.563 & 0.557 \\
\end{longtable}

The ablation audit clarifies what the measurement layer contributes.
Event flags alone are not sufficient; they mainly identify eligible
situations. Predictive power appears when event construction is combined
with contemporaneous friction and activity variables such as signed buy
pressure, order imbalance, wallet participation, pool breadth, and trade
size. This is substantively consistent with the system logic: the
measurement layer creates a domain-specific learning object, but the
model becomes useful when that object is combined with the economic
state variables that define the decision environment.

\textbf{Table 12. Event-layer ablation using XGBoost.}

\begin{longtable}[]{@{}
  >{\raggedright\arraybackslash\hspace{0pt}}p{(\columnwidth - 14\tabcolsep) * \real{0.1250}}
  >{\raggedright\arraybackslash\hspace{0pt}}p{(\columnwidth - 14\tabcolsep) * \real{0.1250}}
  >{\raggedright\arraybackslash\hspace{0pt}}p{(\columnwidth - 14\tabcolsep) * \real{0.1250}}
  >{\raggedright\arraybackslash\hspace{0pt}}p{(\columnwidth - 14\tabcolsep) * \real{0.1250}}
  >{\raggedright\arraybackslash\hspace{0pt}}p{(\columnwidth - 14\tabcolsep) * \real{0.1250}}
  >{\raggedright\arraybackslash\hspace{0pt}}p{(\columnwidth - 14\tabcolsep) * \real{0.1250}}
  >{\raggedright\arraybackslash\hspace{0pt}}p{(\columnwidth - 14\tabcolsep) * \real{0.1250}}
  >{\raggedright\arraybackslash\hspace{0pt}}p{(\columnwidth - 14\tabcolsep) * \real{0.1250}}@{}}
\toprule\noalign{}
\begin{minipage}[b]{\linewidth}\raggedright
\textbf{Target}
\end{minipage} & \begin{minipage}[b]{\linewidth}\raggedright
\textbf{Feature set}
\end{minipage} & \begin{minipage}[b]{\linewidth}\raggedright
\textbf{AUC}
\end{minipage} & \begin{minipage}[b]{\linewidth}\raggedright
\textbf{Acc.}
\end{minipage} & \begin{minipage}[b]{\linewidth}\raggedright
\textbf{Sens.}
\end{minipage} & \begin{minipage}[b]{\linewidth}\raggedright
\textbf{Spec.}
\end{minipage} & \begin{minipage}[b]{\linewidth}\raggedright
\textbf{Bal. acc.}
\end{minipage} & \begin{minipage}[b]{\linewidth}\raggedright
\textbf{F1}
\end{minipage} \\
\midrule\noalign{}
\endhead
\bottomrule\noalign{}
\endlastfoot
1h & Event flags only & 0.501 & 0.516 & 0.099 & 0.899 & 0.499 & 0.163 \\
1h & Activity/tradability variables only & 0.735 & 0.670 & 0.645 & 0.692 &
0.669 & 0.652 \\
1h & Full MFAST-Chain & 0.736 & 0.669 & 0.643 & 0.693 & 0.668 & 0.650 \\
6h & Event flags only & 0.503 & 0.519 & 0.124 & 0.883 & 0.503 & 0.198 \\
6h & Activity/tradability variables only & 0.611 & 0.587 & 0.502 & 0.664 &
0.583 & 0.538 \\
6h & Full MFAST-Chain & 0.611 & 0.586 & 0.498 & 0.667 & 0.583 & 0.536 \\
\end{longtable}

\subsection{Explainable-AI interpretation of the nonlinear expert-system model}\label{explainable-ai-interpretation-of-the-nonlinear-expert-system-model}

The fitted XGBoost explanation model is estimated on an
80,000-observation 2024 training sample and evaluated on a
60,000-observation 2025-January 2026 test sample. It obtains AUC 0.742,
accuracy 0.674, sensitivity 0.643, specificity 0.702, and balanced
accuracy 0.673 for the positive 1-hour return target. This performance
is close to the model-family audit and gives a suitable basis for model
interpretation. The interpretation results show that the nonlinear
expert system is not driven primarily by the event flags themselves.
Instead, it uses signed trading pressure and market-state variables that
describe how the event unfolds inside the hour. This distinction is
important for the expert-system contribution: the event-measurement layer defines a
valid decision object, while the expert-system model learns which event
states are likely to be followed by short-horizon price continuation.

Table 13 reports the top SHAP variables for the positive 1-hour return
model. Buy pressure is the most important feature, followed by sell
pressure and net buy pressure. Higher buy pressure and higher net buy
pressure increase the predicted probability of a positive return,
whereas higher sell pressure decreases it. Order imbalance, pool
breadth, transaction count, and project count add information, but their
contributions are smaller than signed trading pressure. The result
supports a short-horizon market-state interpretation: short-horizon predictability
comes less from raw activity size alone and more from whether the
activity is directionally imbalanced and broadly tradable across pools
and venues. Appendix Table D1 and Appendix Figures D.1-D.2 provide the corresponding dependence diagnostics for selected event and participation variables.

\textbf{Table 13. SHAP interpretation of the XGBoost positive 1-hour
return model.}

\begin{longtable}[]{@{}
  >{\raggedright\arraybackslash\hspace{0pt}}p{(\columnwidth - 8\tabcolsep) * \real{0.2000}}
  >{\raggedright\arraybackslash\hspace{0pt}}p{(\columnwidth - 8\tabcolsep) * \real{0.2000}}
  >{\raggedright\arraybackslash\hspace{0pt}}p{(\columnwidth - 8\tabcolsep) * \real{0.2000}}
  >{\raggedright\arraybackslash\hspace{0pt}}p{(\columnwidth - 8\tabcolsep) * \real{0.2000}}
  >{\raggedright\arraybackslash\hspace{0pt}}p{(\columnwidth - 8\tabcolsep) * \real{0.2000}}@{}}
\toprule\noalign{}
\begin{minipage}[b]{\linewidth}\raggedright
\textbf{Rank}
\end{minipage} & \begin{minipage}[b]{\linewidth}\raggedright
\textbf{Feature}
\end{minipage} & \begin{minipage}[b]{\linewidth}\raggedright
\textbf{Mean \textbar SHAP\textbar{}}
\end{minipage} & \begin{minipage}[b]{\linewidth}\raggedright
\textbf{High-low SHAP}
\end{minipage} & \begin{minipage}[b]{\linewidth}\raggedright
\textbf{Interpretation}
\end{minipage} \\
\midrule\noalign{}
\endhead
\bottomrule\noalign{}
\endlastfoot
1 & Buy pressure & 0.4264 & 1.0044 & Higher values increase positive 1h
probability \\
2 & Sell pressure & 0.2200 & -0.5226 & Higher values decrease positive
1h probability \\
3 & Net buy pressure & 0.1511 & 0.4092 & Higher values increase positive
1h probability \\
4 & Log VWAP price & 0.1295 & 0.0756 & Higher values increase positive
1h probability \\
5 & Order imbalance & 0.0578 & 0.0701 & Higher values increase positive
1h probability \\
6 & Log pool count & 0.0497 & 0.0329 & Higher values increase positive
1h probability \\
7 & Log median trade size & 0.0312 & -0.0168 & Higher values decrease
positive 1h probability \\
8 & Log volume per tx & 0.0292 & -0.0302 & Higher values decrease
positive 1h probability \\
9 & Log transaction count & 0.0258 & 0.0309 & Higher values increase
positive 1h probability \\
10 & Log project count & 0.0207 & 0.0294 & Higher values increase
positive 1h probability \\
\end{longtable}

\begin{figure}[!htbp]
\centering
\includegraphics[width=0.95\linewidth]{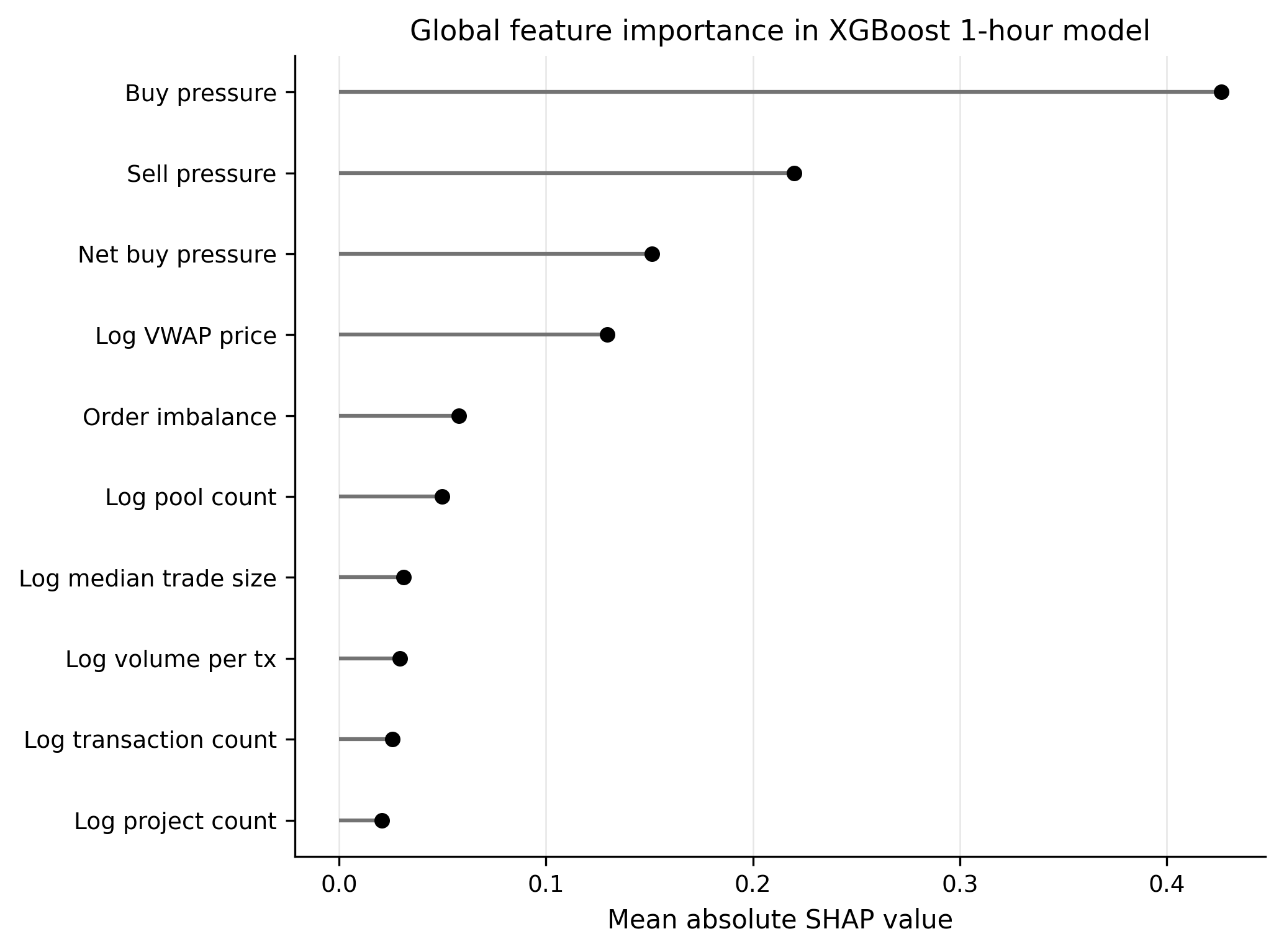}
\caption{Global SHAP importance for the XGBoost positive 1-hour return model.}
\label{fig:shap-importance}
\end{figure}

The SHAP results also clarify why the 72-hour horizon is weaker. The
largest explanatory variables capture immediate buy-sell pressure within
the event hour. Those variables are naturally most informative at short
horizons; after several days, liquidity migration, mean reversion, and
broader token-level shocks can dominate the initial event state. The
interpretation therefore supports using MFAST-Chain as a short-horizon
expert system rather than as a long-horizon forecasting model.

The signed-buy-pressure rule performs slightly better than the
multifeature logistic model at the 1-hour horizon. This finding is
useful rather than damaging: it shows that the expert
system\textquotesingle s central decision variable is interpretable. The
strongest information is the signed direction of token-hour trading
pressure. The full system adds value by identifying tradable event rows,
measuring market breadth and attention, validating thresholds, and
providing deployment discipline around the signal.

Walk-forward validation confirms the same conclusion. Across 19
expanding monthly folds, the 1-hour target yields mean AUC 0.679, median
AUC 0.672, mean accuracy 0.641, and mean F1 0.631. The 6-hour target
yields mean AUC 0.578 and mean accuracy 0.558. The system is therefore
strongest as a 1-hour decision aid, with a weaker but usable 6-hour
extension. The 24-hour and 72-hour horizons should be reported as decay
tests rather than as primary targets.

\section{Deployment demonstration}\label{deployment-demonstration}

The deployment output ranks current token-hour events by predicted
probability of a positive forward return. In the January 2026
deployment-style test, the top 250 1-hour model signals generate a mean
1-hour return of 0.573\%, a median 1-hour return of 0.148\%, and a
positive-return rate of 68.4\%. The same top-ranked events do not remain
attractive at 72 hours, where the mean return is negative. This confirms
that the system should be used for short-horizon monitoring rather than
for delayed execution.

The deployment demonstration also clarifies how an expert-system user
would interact with MFAST-Chain. The system filters the event stream,
removes non-tradable token-hours, computes directionality and attention
features, ranks events, and returns a short list of high-probability
opportunities. A trader or risk analyst can then inspect the event
features, token liquidity, volume, pool breadth, and forward-horizon
recommendation before taking action.

\subsection{Deployment-style ranking output and expert-system use case}\label{deployment-style-ranking-output-and-expert-system-use-case}

The January 2026 exercise evaluates MFAST-Chain as a deployment-style
ranking system. The model is trained on earlier observations, scores
contemporaneous token-hour events, and returns a ranked list rather than
a retrospective coefficient table. The practical output is therefore not
just an AUC value: it is a monitorable decision list containing the event
time, token, predicted probability, realized short-horizon returns,
volume, wallet participation, pool breadth, and imbalance conditions.

Table 14 summarizes the deployment ranking. The 1-hour ranking is
sharply concentrated: the top 25 signals produce a mean 1-hour return of
1.286\%, a median return of 1.197\%, and an 88.0\% positive-return rate.
The full top-250 list remains positive but weaker, with a mean 1-hour
return of 0.573\% and a 68.4\% positive-return rate. The 6-hour ranking
is less stable at the very top and only becomes positive when the list
is broadened to the top 250. This pattern reinforces the
paper\textquotesingle s main deployment conclusion: MFAST-Chain is best
interpreted as a short-horizon monitoring and prioritization system,
with 1-hour alerts as the primary output and 6-hour returns as a
secondary robustness horizon. Appendix Table E1 lists representative top-ranked alerts, while Appendix Table E2 and Appendix Figure E.1 report the rank-bucket audit behind the deployment interpretation.

\textbf{Table 14. Deployment-style top-k ranking performance in January
2026.}

\begin{longtable}[]{@{}
  >{\raggedright\arraybackslash\hspace{0pt}}p{(\columnwidth - 16\tabcolsep) * \real{0.1111}}
  >{\raggedright\arraybackslash\hspace{0pt}}p{(\columnwidth - 16\tabcolsep) * \real{0.1111}}
  >{\raggedright\arraybackslash\hspace{0pt}}p{(\columnwidth - 16\tabcolsep) * \real{0.1111}}
  >{\raggedright\arraybackslash\hspace{0pt}}p{(\columnwidth - 16\tabcolsep) * \real{0.1111}}
  >{\raggedright\arraybackslash\hspace{0pt}}p{(\columnwidth - 16\tabcolsep) * \real{0.1111}}
  >{\raggedright\arraybackslash\hspace{0pt}}p{(\columnwidth - 16\tabcolsep) * \real{0.1111}}
  >{\raggedright\arraybackslash\hspace{0pt}}p{(\columnwidth - 16\tabcolsep) * \real{0.1111}}
  >{\raggedright\arraybackslash\hspace{0pt}}p{(\columnwidth - 16\tabcolsep) * \real{0.1111}}
  >{\raggedright\arraybackslash\hspace{0pt}}p{(\columnwidth - 16\tabcolsep) * \real{0.1111}}@{}}
\toprule\noalign{}
\begin{minipage}[b]{\linewidth}\raggedright
\textbf{Horizon}
\end{minipage} & \begin{minipage}[b]{\linewidth}\raggedright
\textbf{Top-k}
\end{minipage} & \begin{minipage}[b]{\linewidth}\raggedright
\textbf{N}
\end{minipage} & \begin{minipage}[b]{\linewidth}\raggedright
\textbf{Mean prob.\newline (\%)}
\end{minipage} & \begin{minipage}[b]{\linewidth}\raggedright
\textbf{Mean\newline return\newline (\%)}
\end{minipage} & \begin{minipage}[b]{\linewidth}\raggedright
\textbf{Median\newline return\newline (\%)}
\end{minipage} & \begin{minipage}[b]{\linewidth}\raggedright
\textbf{Positive\newline rate (\%)}
\end{minipage} & \begin{minipage}[b]{\linewidth}\raggedright
\textbf{Mean volume\newline (\$)}
\end{minipage} & \begin{minipage}[b]{\linewidth}\raggedright
\textbf{Tokens}
\end{minipage} \\
\midrule\noalign{}
\endhead
\bottomrule\noalign{}
\endlastfoot
1h & 10 & 10 & 92.3 & 1.319 & 0.542 & 80.0 & 301,162 & 6 \\
1h & 25 & 25 & 91.9 & 1.286 & 1.197 & 88.0 & 401,392 & 9 \\
1h & 50 & 50 & 91.6 & 0.855 & 0.510 & 80.0 & 492,186 & 15 \\
1h & 100 & 100 & 91.2 & 0.786 & 0.431 & 82.0 & 669,256 & 26 \\
1h & 250 & 250 & 90.4 & 0.573 & 0.148 & 68.4 & 783,666 & 50 \\
6h & 10 & 10 & 75.2 & -0.579 & -0.654 & 10.0 & 12,384,299 & 3 \\
6h & 25 & 25 & 74.3 & -0.533 & -0.238 & 24.0 & 13,006,989 & 6 \\
6h & 50 & 50 & 73.5 & -0.368 & -0.117 & 44.0 & 11,333,802 & 9 \\
6h & 100 & 100 & 72.7 & -0.120 & 0.024 & 53.0 & 9,308,455 & 11 \\
6h & 250 & 250 & 71.2 & 0.080 & 0.026 & 56.0 & 7,788,908 & 18 \\
\end{longtable}

\begin{figure}[!htbp]
\centering
\includegraphics[width=0.98\linewidth]{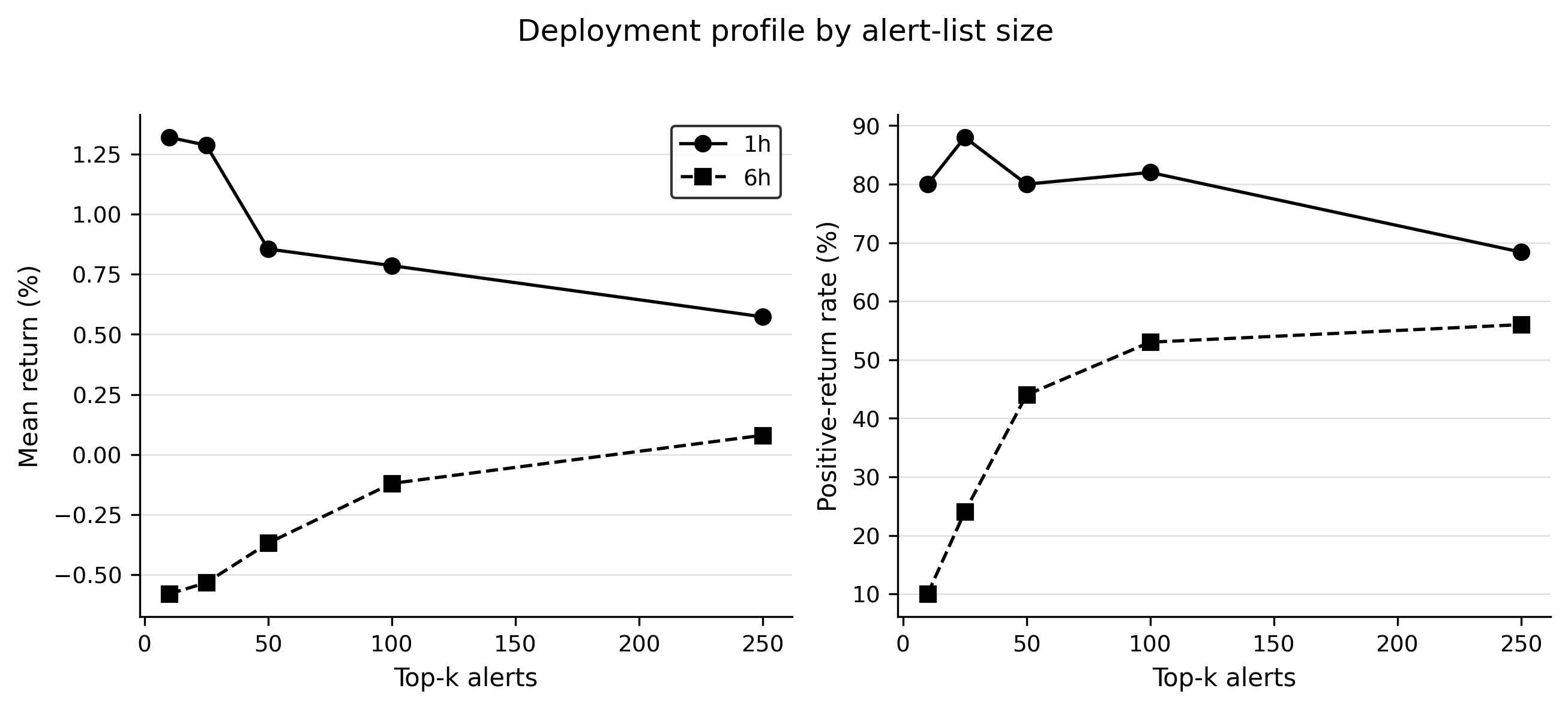}
\caption{Deployment top-k profile for the January 2026 ranking exercise.}
\label{fig:deployment-topk}
\end{figure}

Figure 6 shows the trade-off that a user faces. A very narrow top-k list
has the highest average return and hit rate, but it covers fewer
token-hours and fewer assets. A broader top-k list provides more
opportunities, but performance declines as lower-ranked events are
included. The expert-system output should therefore be used with an
explicit deployment policy, such as reviewing only the top 25 or top 50
1-hour alerts when the objective is precision, or reviewing a broader
list when the objective is market monitoring rather than trade
selection. The workflow for generating those ranked alerts is reported
in Figure 1.

The ranked signals also identify operational constraints that are not
visible in aggregate performance metrics. Some top-ranked events involve
pegged or quasi-stable assets, such as PYUSD or crvFRAX, where a
price-continuation signal may be economically small even if the
classification is correct. A production version should therefore allow
the user to apply an asset-universe filter, exclude pegged assets, set
minimum expected-return thresholds, and require sufficient liquidity
before execution. These filters do not weaken the expert-system claim;
they clarify how the deployment layer turns the statistical model into a
controlled decision-support process.

\section{Robustness and sensitivity}\label{robustness-and-sensitivity}

The robustness checks support three conclusions. First, predictive value
is concentrated at the 1-hour and 6-hour horizons; the 24-hour horizon
is weaker and the 72-hour horizon shows decay after outlier control.
Second, high-conviction event screens remain useful but should be
interpreted as deployment filters rather than as stand-alone trading
rules. Third, the strongest evidence is not a broad crypto-market
effect: the signal is produced by the interaction of event eligibility,
signed buy pressure, wallet participation, and short-horizon ranking.
A final no-leakage deployment audit re-estimates the alert-ranking
exercise after excluding all forward price and forward return fields from
the feature set; this audit is intentionally conservative and is used to
stress-test the deployment interpretation rather than to replace the main
XGBoost model-family comparison.

\subsection{No-leakage deployment and cost-haircut audit}\label{no-leakage-deployment-and-cost-haircut-audit}

A separate deployment audit is designed to protect the paper against
look-ahead leakage. The audit uses the merged event-return panel and drops
all forward price columns and forward-return labels from the feature matrix
before ranking alerts. Because this audit is a conservative
fixed-origin benchmark rather than the main XGBoost specification, the
absolute prediction metrics are lower. This is expected and useful: it shows
how much of the deployment interpretation survives when the ranking system is
forced to use only event-hour information.

\textbf{Table 15. No-leakage fixed-origin deployment audit, January 2025-January 2026.}

\begin{center}
\normalsize
\setlength{\tabcolsep}{2pt}
\begin{tabular}{@{}l >{\raggedright\arraybackslash}p{3.25cm} c c c c c c c c@{}}
\toprule
\textbf{Horizon} & \textbf{Policy} & \textbf{k} & \textbf{Mo.} & \shortstack{\textbf{Mean}\\\textbf{\%}} & \shortstack{\textbf{Median}\\\textbf{\%}} & \shortstack{\textbf{Pos.}\\\textbf{mo.}\\\textbf{\%}} & \shortstack{\textbf{Hit}\\\textbf{\%}} & \textbf{Tokens} & \shortstack{\textbf{Top}\\\textbf{share}\\\textbf{\%}} \\
\midrule
1h & All alerts & 25 & 13 & -0.02 & 0.27 & 92.3 & 62.2 & 6.9 & 35.4 \\
1h & All alerts & 250 & 13 & 0.39 & 0.23 & 92.3 & 58.0 & 19.8 & 27.0 \\
1h & Excl. stable/wrapped & 25 & 13 & 2.65 & 1.86 & 84.6 & 76.0 & 8.4 & 36.9 \\
1h & Excl. stable/wrapped & 250 & 13 & 1.96 & 1.40 & 100.0 & 75.7 & 23.8 & 33.8 \\
6h & All alerts & 25 & 13 & 0.05 & 0.48 & 69.2 & 58.5 & 7.7 & 33.8 \\
6h & All alerts & 250 & 13 & 0.27 & 0.32 & 92.3 & 54.7 & 21.3 & 25.2 \\
6h & Excl. stable/wrapped & 25 & 13 & 0.94 & 1.89 & 84.6 & 64.9 & 7.3 & 48.6 \\
6h & Excl. stable/wrapped & 250 & 13 & 1.31 & 1.19 & 84.6 & 60.8 & 21.8 & 41.9 \\
\bottomrule
\end{tabular}
\end{center}

\emph{Note.} The audit uses a fixed-origin no-leakage logistic benchmark trained on a 100,000-row pre-2025 sample, with all forward price fields (price\_1h, price\_6h, price\_24h, and price\_72h) and all forward-return labels excluded from the feature matrix. It is reported as a conservative deployment stress test. The main model-family comparison remains the XGBoost chronology reported in Section 6.

\begin{figure}[!htbp]
\centering
\includegraphics[width=0.98\linewidth]{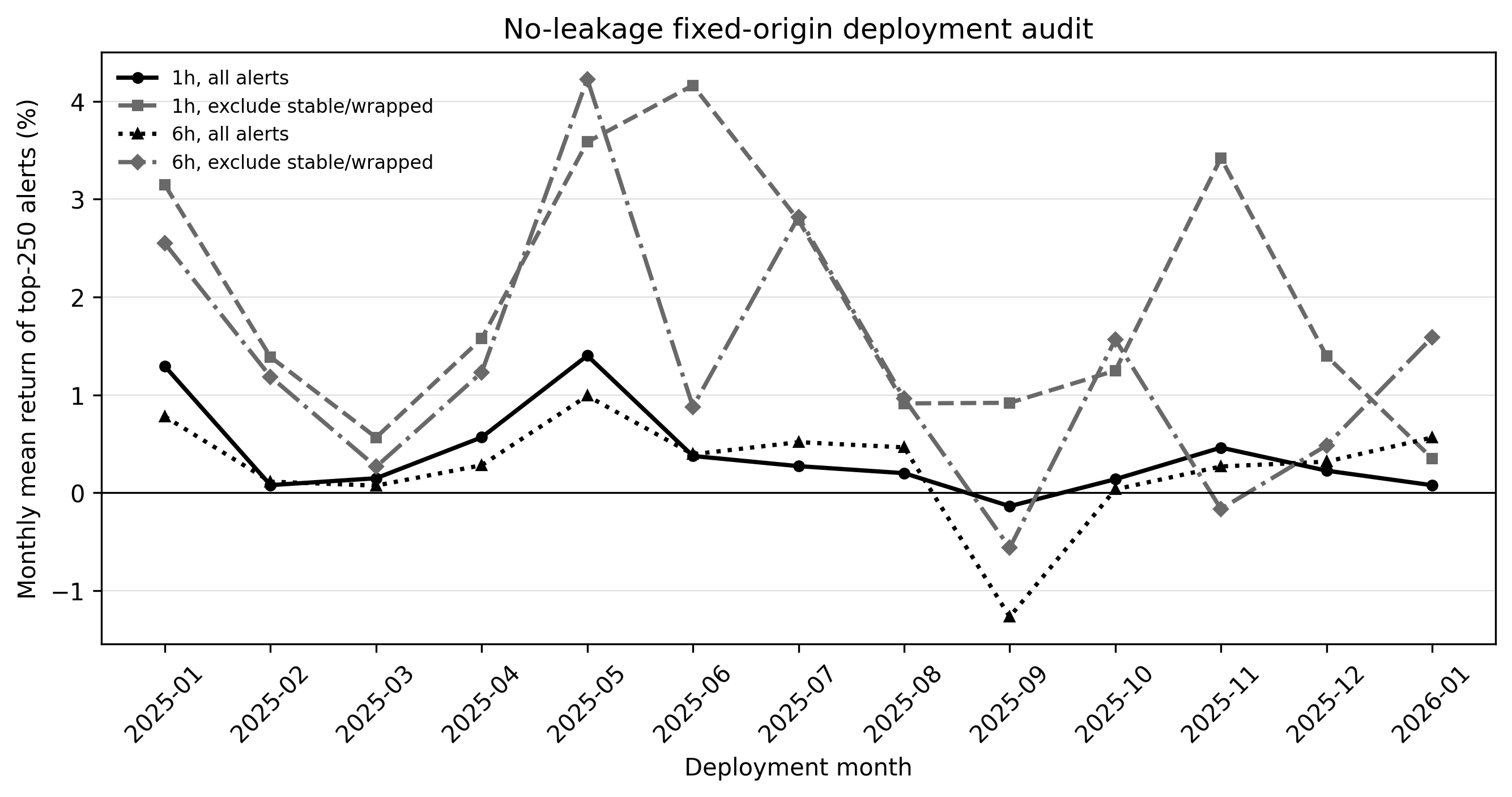}
\caption{No-leakage fixed-origin deployment audit by month.}
\label{fig:no-leakage-monthly-audit}
\end{figure}

Figure \ref{fig:no-leakage-monthly-audit} shows that the no-leakage deployment results are more conservative than the main XGBoost ranking exercise. The all-alert universe is close to break-even in several months, while excluding stable, wrapped, and liquid-staking-like assets improves the average realized return in many months. The audit therefore strengthens the deployment interpretation in a narrower way: the system should not be presented as an automatic trading rule, but as a ranked decision-support layer that requires an explicit asset-universe policy and cost threshold.

\textbf{Table 16. No-leakage cost-haircut sensitivity for deployment alerts.}

\begin{table}[!htbp]
\centering
\normalsize
\setlength{\tabcolsep}{4pt}
\begin{adjustbox}{max width=\textwidth}
\begin{tabular}{l r r r r r}
\toprule
Horizon & Top-k & One-way haircut (bps) & Mean net ret. (\%) & Pos. months (\%) & Alert hit rate (\%) \\
\midrule
1h & 25 & 0 & 1.31 & 88.5 & 69.1 \\
1h & 25 & 25 & 1.06 & 69.2 & 46.8 \\
1h & 25 & 50 & 0.81 & 50.0 & 38.3 \\
1h & 25 & 100 & 0.31 & 34.6 & 29.2 \\
1h & 250 & 0 & 1.17 & 96.2 & 66.8 \\
1h & 250 & 25 & 0.92 & 73.1 & 45.3 \\
1h & 250 & 50 & 0.67 & 57.7 & 36.3 \\
1h & 250 & 100 & 0.17 & 42.3 & 23.6 \\
6h & 25 & 0 & 0.49 & 76.9 & 61.7 \\
6h & 25 & 25 & 0.24 & 69.2 & 49.2 \\
6h & 25 & 50 & -0.01 & 57.7 & 44.9 \\
6h & 25 & 100 & -0.51 & 38.5 & 38.8 \\
6h & 250 & 0 & 0.79 & 88.5 & 57.7 \\
6h & 250 & 25 & 0.54 & 76.9 & 43.9 \\
6h & 250 & 50 & 0.29 & 50.0 & 38.7 \\
6h & 250 & 100 & -0.21 & 26.9 & 30.9 \\
\bottomrule
\end{tabular}
\end{adjustbox}
\end{table}

\emph{Note.} Haircuts subtract 5, 10, 25, 50, or 100 basis points from each realized alert return. The table reports selected 0, 25, 50, and 100 bps cases; the full sensitivity grid is included in the replication outputs.

\textbf{Table 17. No-leakage fixed-origin benchmark classification metrics.}

\begin{table}[!htbp]
\centering
\normalsize
\setlength{\tabcolsep}{5pt}
\begin{tabular}{l r r r r r}
\toprule
Horizon & Months & Mean AUC & Median AUC & Mean accuracy & Mean F1 \\
\midrule
1h & 13 & 0.578 & 0.575 & 0.556 & 0.568 \\
6h & 13 & 0.528 & 0.527 & 0.517 & 0.533 \\
\bottomrule
\end{tabular}
\end{table}

\emph{Note.} The benchmark is deliberately simpler than the main XGBoost model and is included to audit whether deployment ranking survives an explicit no-leakage feature manifest. The 1-hour benchmark has mean AUC 0.578, while the 6-hour benchmark is weaker at 0.528.

\textbf{Table 18. Robustness summary for the main deployment horizons.}

\begin{longtable}[]{@{}
  >{\raggedright\arraybackslash\hspace{0pt}}p{(\columnwidth - 8\tabcolsep) * \real{0.2000}}
  >{\raggedright\arraybackslash\hspace{0pt}}p{(\columnwidth - 8\tabcolsep) * \real{0.2000}}
  >{\raggedright\arraybackslash\hspace{0pt}}p{(\columnwidth - 8\tabcolsep) * \real{0.2000}}
  >{\raggedright\arraybackslash\hspace{0pt}}p{(\columnwidth - 8\tabcolsep) * \real{0.2000}}
  >{\raggedright\arraybackslash\hspace{0pt}}p{(\columnwidth - 8\tabcolsep) * \real{0.2000}}@{}}
\toprule\noalign{}
\begin{minipage}[b]{\linewidth}\raggedright
\textbf{Robustness check}
\end{minipage} & \begin{minipage}[b]{\linewidth}\raggedright
\textbf{Sample or rule}
\end{minipage} & \begin{minipage}[b]{\linewidth}\raggedright
\textbf{N}
\end{minipage} & \begin{minipage}[b]{\linewidth}\raggedright
\textbf{Primary metric}
\end{minipage} & \begin{minipage}[b]{\linewidth}\raggedright
\textbf{Result}
\end{minipage} \\
\midrule\noalign{}
\endhead
\bottomrule\noalign{}
\endlastfoot
Outcome horizon: 1h & All tradable event rows & 548,823 & Winsorized
mean / positive rate & 0.086\% / 48.8\% \\
Outcome horizon: 6h & All tradable event rows & 545,306 & Winsorized
mean / positive rate & 0.095\% / 48.5\% \\
Outcome horizon: 24h & All tradable event rows & 544,125 & Winsorized
mean / positive rate & 0.059\% / 47.2\% \\
Outcome horizon: 72h & All tradable event rows & 541,482 & Winsorized
mean / positive rate & -0.240\% / 46.3\% \\
Event-rule robustness: 1h & High-conviction composite & 77,561 &
Winsorized\newline mean / positive rate & 0.246\% / 49.4\% \\
Event-rule robustness: 6h & High-conviction composite & 77,303 &
Winsorized\newline mean / positive rate & 0.135\% / 48.4\% \\
\end{longtable}

Note. Returns are winsorized at the 1st and 99th percentiles for
robustness summaries. The full horizon, subperiod, event-screen distribution, and event-rule checks
are reported in Appendix Figure G.1 and Appendix Tables G1-G3.

\section{Discussion}\label{discussion}

The MFAST-Chain results support a measurement-centered expert-system
contribution. The strongest result is not that a flexible classifier can
fit on-chain data. The stronger result is that a carefully defined event
domain changes the quality of prediction and interpretation. Broad
activity screens identify many token-hours but are too diffuse for
deployment; high-conviction combinations of volume, directional
pressure, wallet participation, and pool breadth produce a cleaner
decision domain. Once that domain is defined, nonlinear models improve
short-horizon classification and SHAP diagnostics show that the
predictions are anchored in interpretable market states rather than
opaque token identifiers or arbitrary time effects. The no-leakage audit
also shows that deployment performance is materially affected by asset-
universe filters and assumed costs, which is why MFAST-Chain should be
framed as a decision-support system rather than as an automatic trading
bot.

The results also identify a boundary condition. High-volume activity is
not automatically predictive. Trader attention and signed buy pressure
are more informative than volume alone. This matters for expert-system
design because it prevents a naive rule that treats all high-volume
events as opportunities. The system must distinguish intensity from
directionality and market breadth.

\section{Limitations and future work}\label{limitations-and-future-work}

The analysis has four limitations. First, VWAP-based token prices are
reconstructed from DEX trade records rather than from a consolidated
market-data feed. This is appropriate for on-chain execution but can
differ from centralized-exchange prices. Second, the execution model
does not yet include gas costs, slippage, sandwich risk, or order-size
capacity beyond the event screens. Third, the model predicts the sign of
forward returns, not realized net portfolio performance after all costs.
Fourth, the current dataset contains on-chain event features but no
external text, so it should not be interpreted as evidence about
language-model semantic ability.

Several extensions remain. The deployment layer can be expanded by
adding gas costs, slippage estimates, MEV and sandwich-exposure
measures, and explicit order-size capacity constraints. A second
extension would connect token-hour events to public news, social-media
text, or protocol announcements, allowing the system to combine on-chain
market states with external information. Those extensions would broaden
the setting, but they do not change the present contribution: the
current study establishes the measurement, validation, prediction,
interpretation, and deployment pipeline using fully auditable on-chain
traces.

\section{Conclusion}\label{conclusion}

MFAST-Chain develops a tradability-screened expert system for on-chain
event trading. Using Allium Ethereum DEX data from January 2024 through
January 2026, the paper constructs a 551,288-row token-hour event-return
panel and shows that short-horizon return predictability depends on how
events are measured, screened, modeled, interpreted, and ranked. The
results show that predictive value is strongest at the 1-hour horizon,
remains weaker but usable at 6 hours, and largely decays by 24 to 72
hours. Model-family comparisons show that XGBoost and random forests
outperform simpler baselines for 1-hour prediction, while SHAP
diagnostics identify buy pressure, sell pressure, net buy pressure, and
wallet participation as the main explanatory drivers. The deployment
exercise demonstrates the practical output of the expert system: a ranked
alert list whose usefulness depends on horizon choice, asset-universe
filters, and execution-cost assumptions. The final contribution is
therefore not a generic crypto-return forecast, but a reproducible
expert-system architecture for turning transparent but noisy on-chain
traces into validated, interpretable, and deployable decision support.

\section{Reproducibility, data availability, and declarations}\label{reproducibility-data-availability-and-declarations}

The empirical pipeline is organized as a reproducible event-return
workflow. Raw trade records are obtained from Allium DEX trade tables,
transformed into token-hour aggregates, screened into tradable event
observations, and linked to VWAP-based forward returns at 1-, 6-, 24-,
and 72-hour horizons. The same scripts generate the sample diagnostics,
event-validation tables, model-family comparisons, SHAP diagnostics,
deployment-ranking tables, no-leakage deployment audits, cost-haircut
sensitivity checks, and appendix robustness outputs.

\textbf{Table 19. Reproducibility and empirical audit trail.}

\begin{longtable}[]{@{}
  >{\raggedright\arraybackslash\hspace{0pt}}p{(\columnwidth - 2\tabcolsep) * \real{0.5000}}
  >{\raggedright\arraybackslash\hspace{0pt}}p{(\columnwidth - 2\tabcolsep) * \real{0.5000}}@{}}
\toprule\noalign{}
\begin{minipage}[b]{\linewidth}\raggedright
\textbf{Item}
\end{minipage} & \begin{minipage}[b]{\linewidth}\raggedright
\textbf{Paper implementation}
\end{minipage} \\
\midrule\noalign{}
\endhead
\bottomrule\noalign{}
\endlastfoot
Observation unit & Token-hour event observation; each row summarizes
aggregate activity for one token in one event hour. \\
Raw data source & Allium Ethereum DEX trade data; raw vendor tables are
not redistributed. \\
Derived dataset & Merged event-return panel with 551,288 tradable
token-hour observations from January 2024 through January 2026. \\
Code package & Python scripts generate the event panel, validation
tables, chronological models, SHAP diagnostics, deployment rankings, and
appendix outputs. \\
Leakage control & Features are computed at or before the event hour; the
post-period data buffer is used only to measure forward returns. \\
Replicability boundary & Results are reproducible for users with access
to Allium or an equivalent DEX trade source with token amounts, dollar
amounts, timestamps, and token identifiers. \\
\end{longtable}

Data availability. The raw Allium trade tables are subject to provider
access restrictions and are not redistributed. The derived event-return
panel, code package, and deterministic output tables can be shared
subject to data-provider terms and anonymization of API credentials.

Declaration of competing interest. The author declares no known
competing financial interests or personal relationships that could have
appeared to influence the work reported in this article.

Declaration of generative AI and AI-assisted technologies in the writing
process. During preparation of this manuscript, generative AI and
AI-assisted tools were used for language editing, formatting support,
and drafting assistance. The author reviewed and edited the manuscript
and takes full responsibility for the final content.

\appendix
\section{Supplementary validation and implementation details}\label{appendix-a.-supplementary-validation-and-implementation-details}

Appendix A reports extended material that is useful for verification but
too detailed for the main text: the full threshold grid for volume,
imbalance, transaction-count, wallet-count, and pool-count rules;
additional event-validation tables for 1-hour, 6-hour, 24-hour, and
72-hour outcomes; monthly walk-forward fold diagnostics; hyperparameter
settings for nonlinear classifiers; and robustness checks excluding the
largest tokens and the lowest-liquidity event rows.

\section{Extended threshold-search audit}\label{appendix-b.-extended-threshold-search-audit}

The full replication package reports the complete threshold grid. The
main manuscript reports only the rules that dominate on the
coverage/signal trade-off. Additional grid cells are useful for audit
purposes because they show that extremely narrow rules can produce high
mean returns but too few observations, while very broad rules increase
coverage at the cost of weaker signal quality.

\textbf{Table A1. Main threshold-search rules retained for the appendix
audit trail.}

\begin{longtable}[]{@{}
  >{\raggedright\arraybackslash\hspace{0pt}}p{(\columnwidth - 14\tabcolsep) * \real{0.1250}}
  >{\raggedright\arraybackslash\hspace{0pt}}p{(\columnwidth - 14\tabcolsep) * \real{0.1250}}
  >{\raggedright\arraybackslash\hspace{0pt}}p{(\columnwidth - 14\tabcolsep) * \real{0.1250}}
  >{\raggedright\arraybackslash\hspace{0pt}}p{(\columnwidth - 14\tabcolsep) * \real{0.1250}}
  >{\raggedright\arraybackslash\hspace{0pt}}p{(\columnwidth - 14\tabcolsep) * \real{0.1250}}
  >{\raggedright\arraybackslash\hspace{0pt}}p{(\columnwidth - 14\tabcolsep) * \real{0.1250}}
  >{\raggedright\arraybackslash\hspace{0pt}}p{(\columnwidth - 14\tabcolsep) * \real{0.1250}}
  >{\raggedright\arraybackslash\hspace{0pt}}p{(\columnwidth - 14\tabcolsep) * \real{0.1250}}@{}}
\toprule\noalign{}
\begin{minipage}[b]{\linewidth}\raggedright
\textbf{Candidate\newline rule}
\end{minipage} & \begin{minipage}[b]{\linewidth}\raggedright
\textbf{Events}
\end{minipage} & \begin{minipage}[b]{\linewidth}\raggedright
\textbf{Assets}
\end{minipage} & \begin{minipage}[b]{\linewidth}\raggedright
\textbf{1h mean}
\end{minipage} & \begin{minipage}[b]{\linewidth}\raggedright
\textbf{6h mean}
\end{minipage} & \begin{minipage}[b]{\linewidth}\raggedright
\textbf{24h mean}
\end{minipage} & \begin{minipage}[b]{\linewidth}\raggedright
\textbf{72h mean}
\end{minipage} & \begin{minipage}[b]{\linewidth}\raggedright
\textbf{Decision}
\end{minipage} \\
\midrule\noalign{}
\endhead
\bottomrule\noalign{}
\endlastfoot
Vol \textgreater= \$100k; imb \textgreater= 0.60; tx \textgreater= 50;
wallets \textgreater= 10 & 24,573 & 338 & 0.28\% & 0.27\% & 0.08\% &
-0.29\% & Main\newline high-conviction rule \\
Vol \textgreater= \$100k; imb \textgreater= 0.60; tx \textgreater= 25;
wallets \textgreater= 10 & 51,969 & 446 & 0.18\% & 0.18\% & 0.09\% &
-0.13\% & Higher-coverage\newline variant \\
Vol \textgreater= \$100k; imb \textgreater= 0.80; tx \textgreater= 50;
wallets \textgreater= 10 & 12,438 & 229 & 0.17\% & 0.16\% & 0.04\% &
-0.28\% & Stricter imbalance\newline variant \\
Vol \textgreater= \$500k; imb \textgreater= 0.60; tx \textgreater= 50;
wallets \textgreater= 10 & 10,649 & 172 & 0.15\% & 0.14\% & 0.02\% &
-0.13\% & High-volume\newline robustness \\
Vol \textgreater= \$100k; imb \textgreater= 0.80; tx \textgreater= 25;
wallets \textgreater= 10 & 27,203 & 345 & 0.11\% & 0.11\% & 0.02\% &
-0.21\% & Imbalance/coverage\newline variant \\
\end{longtable}

Note. Table A1 duplicates the selected main-grid rules for appendix
continuity. The complete grid is available in the analysis outputs and
includes additional volume, imbalance, transaction-count, and
wallet-count combinations.

\section{Model-family audit and tuning details}\label{appendix-c.-model-family-audit-and-tuning-details}

Appendix C reports the model-family audit supporting the expert-system
comparison of interpretable and nonlinear classifiers. To keep the
nonlinear audit reproducible and comparable across model families, the
diagnostic comparison uses a fixed chronological design with a capped
temporal evaluation sample drawn from the 2024 training period and the
2025-January 2026 test period. The full-sample regularized logistic
estimates and expanding walk-forward results remain the main empirical
evidence in the paper.

\textbf{Table C1. Compact model-tuning summary for the model-family
audit.}

\begin{longtable}[]{@{}
  >{\raggedright\arraybackslash\hspace{0pt}}p{(\columnwidth - 2\tabcolsep) * \real{0.5000}}
  >{\raggedright\arraybackslash\hspace{0pt}}p{(\columnwidth - 2\tabcolsep) * \real{0.5000}}@{}}
\toprule\noalign{}
\begin{minipage}[b]{\linewidth}\raggedright
\textbf{Model}
\end{minipage} & \begin{minipage}[b]{\linewidth}\raggedright
\textbf{Key tuning / implementation setting}
\end{minipage} \\
\midrule\noalign{}
\endhead
\bottomrule\noalign{}
\endlastfoot
Logistic (L2) & Standardized variables, median imputation, 2024 training
and 2025-Jan. 2026 test split. \\
LASSO logistic (L1) & L1-penalized log-loss model estimated with
stochastic gradient descent; alpha=1e-4. \\
Random forest & 30 trees, max depth 7, minimum leaf size 150, balanced
subsampling. \\
XGBoost & 80 trees, max depth 3, learning rate 0.07, subsample=0.85,
colsample=0.85, lambda=2.0, min child weight=50. \\
MLP & One hidden layer with 16 units, ReLU, alpha=1e-4, early stopping,
max 15 epochs. \\
\end{longtable}

\FloatBarrier
\setcounter{figure}{0}\renewcommand{\thefigure}{D.\arabic{figure}}
\section{SHAP interpretation and nonlinear-model diagnostics}\label{appendix-d.-shap-interpretation-and-nonlinear-model-diagnostics}

Appendix D provides the explainable-AI diagnostics that support the
main-text SHAP summary. The diagnostics are estimated on the same
chronological design used in the model-family audit: the XGBoost
classifier is trained on 2024 event observations and interpreted on a
held-out 2025-January 2026 sample. SHAP values are computed for a random
held-out subsample to make the interpretation tractable while preserving
the temporal separation between training and evaluation.

\textbf{Table D1. SHAP dependence by feature quartile for selected
variables.}

\begin{longtable}[]{@{}
  >{\raggedright\arraybackslash\hspace{0pt}}p{(\columnwidth - 8\tabcolsep) * \real{0.2000}}
  >{\raggedright\arraybackslash\hspace{0pt}}p{(\columnwidth - 8\tabcolsep) * \real{0.2000}}
  >{\raggedright\arraybackslash\hspace{0pt}}p{(\columnwidth - 8\tabcolsep) * \real{0.2000}}
  >{\raggedright\arraybackslash\hspace{0pt}}p{(\columnwidth - 8\tabcolsep) * \real{0.2000}}
  >{\raggedright\arraybackslash\hspace{0pt}}p{(\columnwidth - 8\tabcolsep) * \real{0.2000}}@{}}
\toprule\noalign{}
\begin{minipage}[b]{\linewidth}\raggedright
\textbf{Feature}
\end{minipage} & \begin{minipage}[b]{\linewidth}\raggedright
\textbf{Quartile}
\end{minipage} & \begin{minipage}[b]{\linewidth}\raggedright
\textbf{Feature mean}
\end{minipage} & \begin{minipage}[b]{\linewidth}\raggedright
\textbf{Mean SHAP}
\end{minipage} & \begin{minipage}[b]{\linewidth}\raggedright
\textbf{N}
\end{minipage} \\
\midrule\noalign{}
\endhead
\bottomrule\noalign{}
\endlastfoot
Net buy pressure & Q1 low & -0.7208 & -0.1767 & 2000 \\
Net buy pressure & Q2 & -0.1569 & -0.1014 & 2000 \\
Net buy pressure & Q3 & 0.1378 & 0.0861 & 2000 \\
Net buy pressure & Q4 high & 0.6808 & 0.2325 & 2000 \\
Buy pressure & Q1 low & 0.1396 & -0.4833 & 2000 \\
Buy pressure & Q2 & 0.4216 & -0.3738 & 2000 \\
Buy pressure & Q3 & 0.5689 & 0.3049 & 2000 \\
Buy pressure & Q4 high & 0.8404 & 0.5211 & 2000 \\
Log unique wallets & Q1 low & 2.1018 & -0.0002 & 2000 \\
Log unique wallets & Q2 & 2.5 & -0.0006 & 2000 \\
Log unique wallets & Q3 & 2.8359 & 0.0039 & 2000 \\
Log unique wallets & Q4 high & 3.3643 & 0.0025 & 2000 \\
Order imbalance & Q1 low & 0.058 & -0.0482 & 2000 \\
Order imbalance & Q2 & 0.2361 & -0.0022 & 2000 \\
Order imbalance & Q3 & 0.5146 & 0.0267 & 2000 \\
Order imbalance & Q4 high & 0.8875 & 0.022 & 2000 \\
\end{longtable}

Figures D.1 and D.2 visualize the same dependence patterns for net buy pressure and unique-wallet participation.

\begin{figure}[!htbp]
\centering
\includegraphics[width=0.92\linewidth]{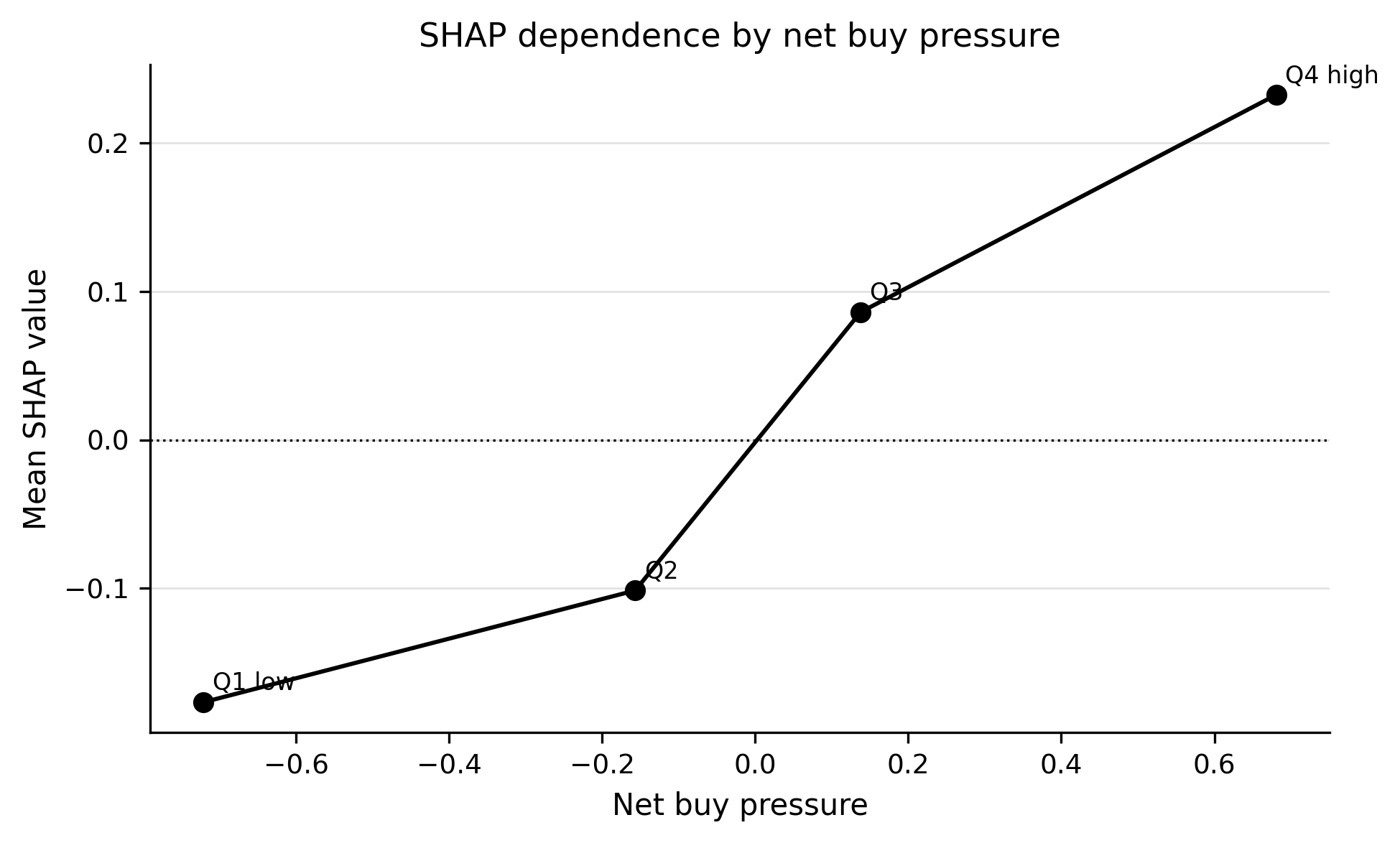}
\caption{SHAP dependence for net buy pressure.}
\label{fig:shap-net-buy}
\end{figure}

\begin{figure}[!htbp]
\centering
\includegraphics[width=0.92\linewidth]{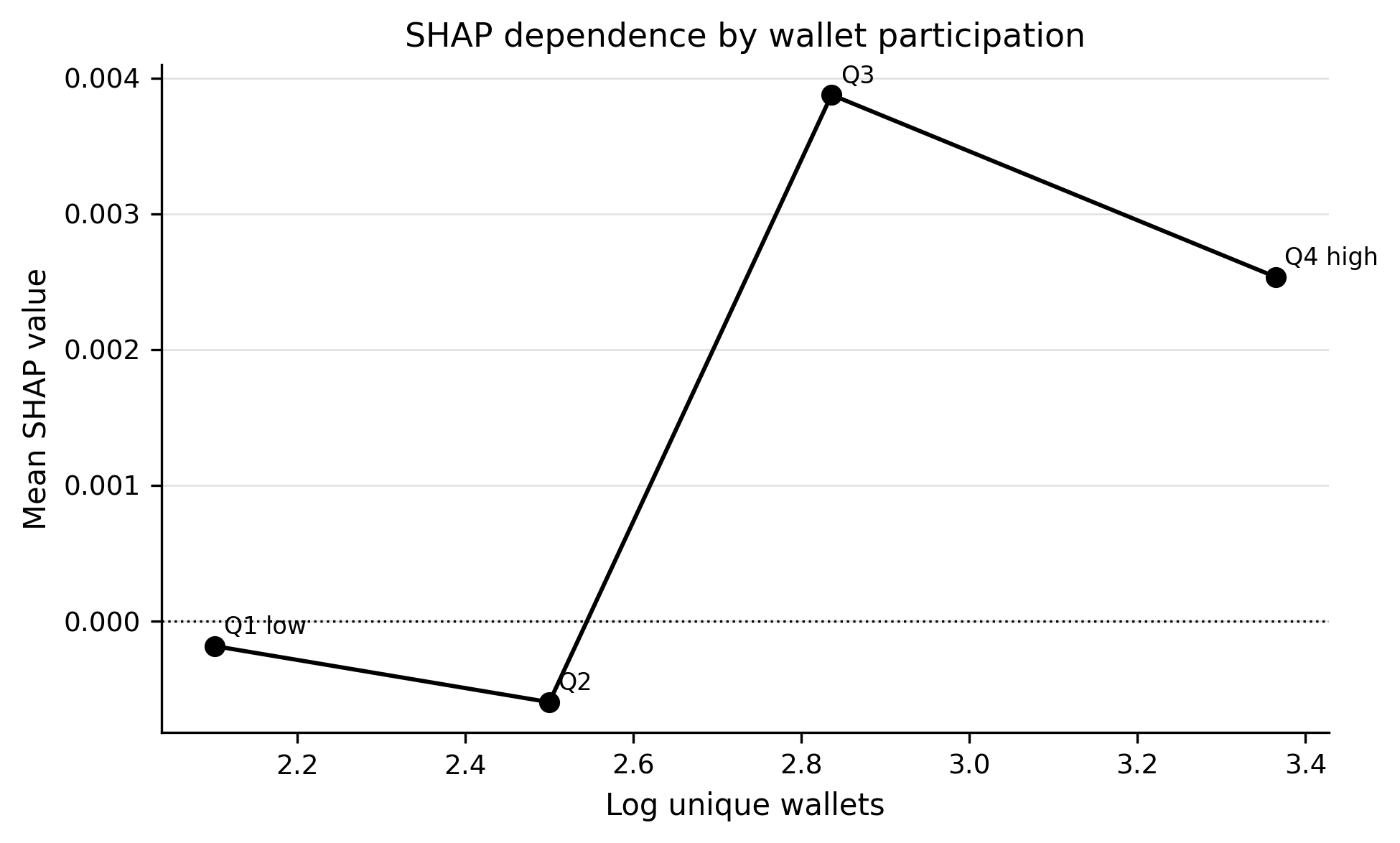}
\caption{SHAP dependence for unique-wallet participation.}
\label{fig:shap-wallets}
\end{figure}

\FloatBarrier
\setcounter{figure}{0}\renewcommand{\thefigure}{E.\arabic{figure}}
\section{Deployment signal list and operational decision policy}\label{appendix-e.-deployment-signal-list-and-operational-decision-policy}

Appendix E reports the detailed January 2026 deployment-style signal
list behind the main-text top-k summary. The table is a decision-support
audit rather than an automatic trading recommendation. It shows the form
of the expert-system output that a trader, risk analyst, or researcher
would inspect before applying execution constraints, stable-asset
exclusions, liquidity requirements, and position-size rules.

\textbf{Table E1. Top 12 January 2026 1-hour deployment alerts.}

\begin{table}[!htbp]
\centering
\normalsize
\setlength{\tabcolsep}{3pt}
\begin{adjustbox}{max width=\textwidth}
\begin{tabular}{r l l r r r r r r r}
\toprule
Rank & Event hour & Token & Prob. (\%) & 1h ret. (\%) & 6h ret. (\%) & Volume (\$) & Txs & Wallets & Imbalance \\
\midrule
1 & 2026-01-19 18:00 & ETH+ & 93.0 & -0.016 & -0.574 & 358,312 & 75 & 6 & 0.988 \\
2 & 2026-01-21 14:00 & SYRUP & 92.5 & 6.481 & 7.561 & 218,959 & 48 & 7 & 1.000 \\
3 & 2026-01-03 23:00 & ONDO & 92.4 & 0.374 & 1.894 & 116,655 & 23 & 5 & 1.000 \\
4 & 2026-01-19 18:00 & weETH & 92.3 & -0.047 & -0.721 & 424,336 & 12 & 5 & 0.996 \\
5 & 2026-01-26 23:00 & msETH & 92.2 & 0.170 & n/a & 452,597 & 78 & 12 & 1.000 \\
6 & 2026-01-06 12:00 & ONDO & 92.1 & 0.966 & -3.919 & 350,116 & 54 & 11 & 1.000 \\
7 & 2026-01-01 11:00 & SYRUP & 92.1 & 3.012 & 7.246 & 151,764 & 94 & 11 & 1.000 \\
8 & 2026-01-03 13:00 & ONDO & 92.1 & 0.710 & 1.270 & 312,945 & 43 & 7 & 0.992 \\
9 & 2026-01-21 20:00 & crvFRAX & 91.9 & 0.082 & 0.109 & 382,703 & 11 & 5 & 0.999 \\
10 & 2026-01-07 07:00 & ONDO & 91.9 & 1.457 & -1.371 & 243,233 & 35 & 7 & 0.999 \\
11 & 2026-01-10 13:00 & PYUSD & 91.9 & -0.009 & -0.011 & 3,412,616 & 16 & 6 & 0.993 \\
12 & 2026-01-20 05:00 & SYRUP & 91.9 & 2.013 & 2.830 & 209,368 & 63 & 10 & 0.998 \\
\bottomrule
\end{tabular}
\end{adjustbox}
\end{table}

Table E1 shows that the top-ranked alerts are dominated by
directional-imbalance events with high predicted probabilities. Several
produce positive 1-hour returns, but not all alerts are successful. This
is expected in a probabilistic expert system. The output should be
interpreted as a prioritization layer that identifies which token-hour
events deserve immediate attention, not as an unconditional trading
command.

\textbf{Table E2. January 2026 1-hour performance by deployment-rank
bucket.}

\begin{longtable}[]{@{}
  >{\raggedright\arraybackslash\hspace{0pt}}p{(\columnwidth - 12\tabcolsep) * \real{0.1429}}
  >{\raggedright\arraybackslash\hspace{0pt}}p{(\columnwidth - 12\tabcolsep) * \real{0.1429}}
  >{\raggedright\arraybackslash\hspace{0pt}}p{(\columnwidth - 12\tabcolsep) * \real{0.1429}}
  >{\raggedright\arraybackslash\hspace{0pt}}p{(\columnwidth - 12\tabcolsep) * \real{0.1429}}
  >{\raggedright\arraybackslash\hspace{0pt}}p{(\columnwidth - 12\tabcolsep) * \real{0.1429}}
  >{\raggedright\arraybackslash\hspace{0pt}}p{(\columnwidth - 12\tabcolsep) * \real{0.1429}}
  >{\raggedright\arraybackslash\hspace{0pt}}p{(\columnwidth - 12\tabcolsep) * \real{0.1429}}@{}}
\toprule\noalign{}
\begin{minipage}[b]{\linewidth}\raggedright
\textbf{Rank bucket}
\end{minipage} & \begin{minipage}[b]{\linewidth}\raggedright
\textbf{N}
\end{minipage} & \begin{minipage}[b]{\linewidth}\raggedright
\textbf{Mean prob.\newline (\%)}
\end{minipage} & \begin{minipage}[b]{\linewidth}\raggedright
\textbf{Mean 1h ret. (\%)}
\end{minipage} & \begin{minipage}[b]{\linewidth}\raggedright
\textbf{Median 1h ret. (\%)}
\end{minipage} & \begin{minipage}[b]{\linewidth}\raggedright
\textbf{Positive\newline rate (\%)}
\end{minipage} & \begin{minipage}[b]{\linewidth}\raggedright
\textbf{Tokens}
\end{minipage} \\
\midrule\noalign{}
\endhead
\bottomrule\noalign{}
\endlastfoot
1-25 & 25 & 91.9 & 1.286 & 1.197 & 88.0 & 9 \\
26-50 & 25 & 91.3 & 0.423 & 0.379 & 72.0 & 10 \\
51-100 & 50 & 90.8 & 0.716 & 0.213 & 84.0 & 22 \\
101-150 & 50 & 90.3 & 0.663 & 0.385 & 74.0 & 22 \\
151-200 & 50 & 89.8 & 0.427 & 0.010 & 56.0 & 28 \\
201-250 & 50 & 89.5 & 0.204 & -0.001 & 48.0 & 25 \\
\end{longtable}

Figure E.1 complements Table E2 by showing the dispersion of realized
returns within rank buckets. The box-plot view is important because a
small number of extreme token-hour returns can distort mean-based
summaries. The top bucket remains attractive because its median and
positive-rate evidence are strong, not only because its mean is high.

\begin{figure}[!htbp]
\centering
\includegraphics[width=0.95\linewidth]{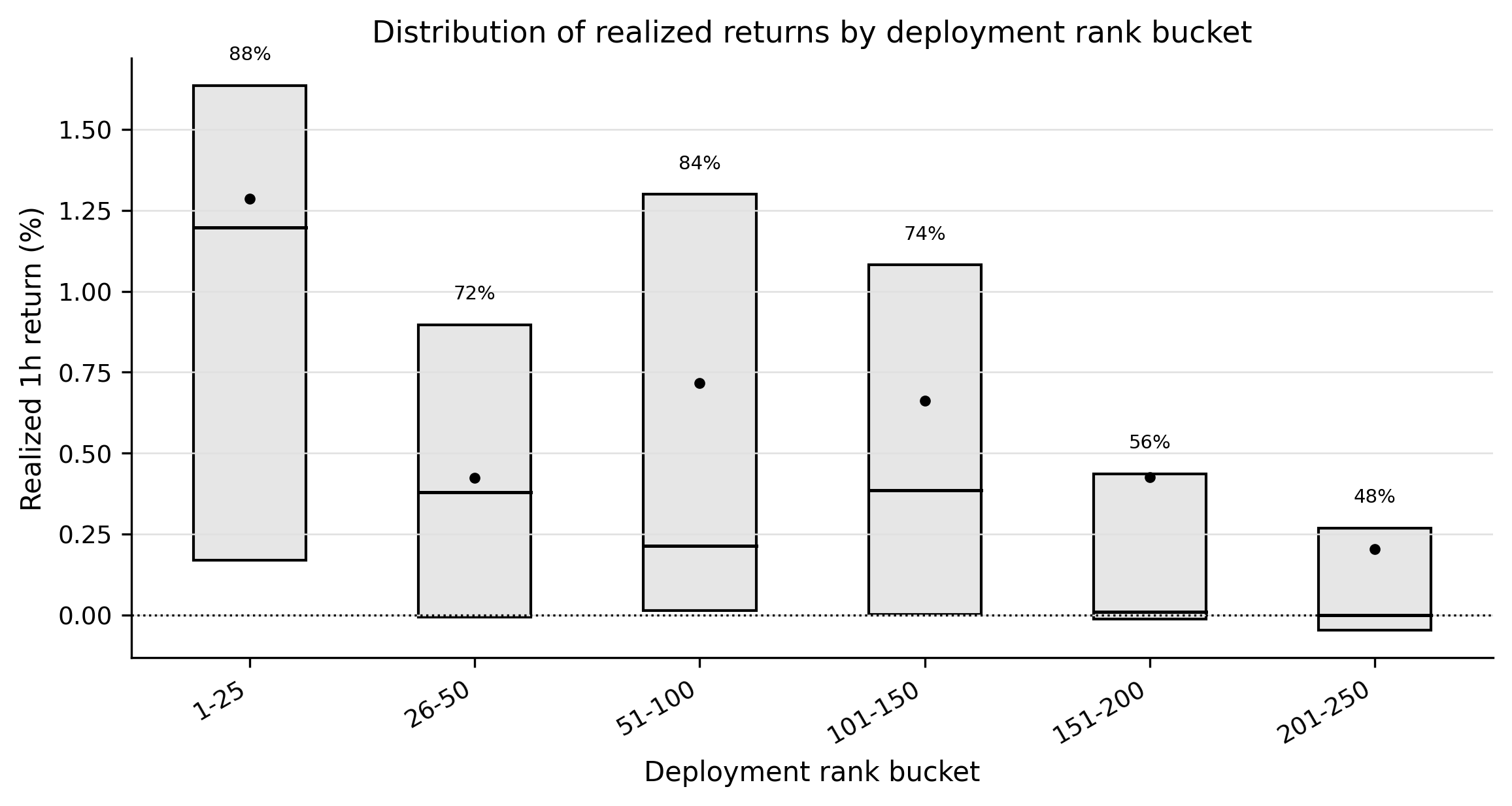}
\caption{Distribution of realized 1-hour returns by deployment-rank bucket.}
\label{fig:deployment-bucket-boxplot}
\end{figure}

A production deployment policy would combine the MFAST-Chain score with
four additional safeguards. First, the user selects the decision
horizon, with 1-hour ranking as the default. Second, the user applies
token-universe filters to remove stable, wrapped, or otherwise
inappropriate assets. Third, the user imposes minimum volume, wallet,
and pool-breadth conditions before execution. Fourth, the system records
all alerts, including non-traded alerts, so that post-deployment
monitoring can distinguish model deterioration from discretionary
filtering.

\section{Formal notation and leakage-control checklist}\label{appendix-f.-formal-notation-and-leakage-control-checklist}

Appendix F reports the formal notation and leakage-control checklist for
the empirical pipeline. The main text reports the core formulas for VWAP
construction, event definition, forward-return labeling, probability
estimation, and deployment ranking. The supplemental checklist verifies
that (i) all features are computed at or before the event hour, (ii) the
post-period buffer is used only for outcome measurement, (iii) duplicate
token-hour rows are removed before model estimation, (iv) stablecoin and
base-asset filters are applied before event construction, and (v)
chronological splits prevent future outcomes from entering feature
construction.

\FloatBarrier
\setcounter{figure}{0}\renewcommand{\thefigure}{G.\arabic{figure}}
\section{Robustness and sensitivity audit}\label{appendix-g.-robustness-and-sensitivity-audit}

Appendix G reports the robustness tables supporting Section 8. The
purpose is not to multiply the main empirical claims, but to show that
the short-horizon interpretation survives alternative outcome horizons,
event-rule definitions, and calendar subperiods. The appendix also
clarifies why the 72-hour results are treated as decay/reversal evidence
rather than as the primary deployment horizon.

Figure G.1 provides a distributional robustness check for the main event
screens. The figure is intentionally shown as a box plot rather than a
bar chart because it reveals the heavy-tailed dispersion around each
screen and prevents the validation claim from depending only on mean
returns.

\begin{figure}[!htbp]
\centering
\includegraphics[width=0.96\linewidth]{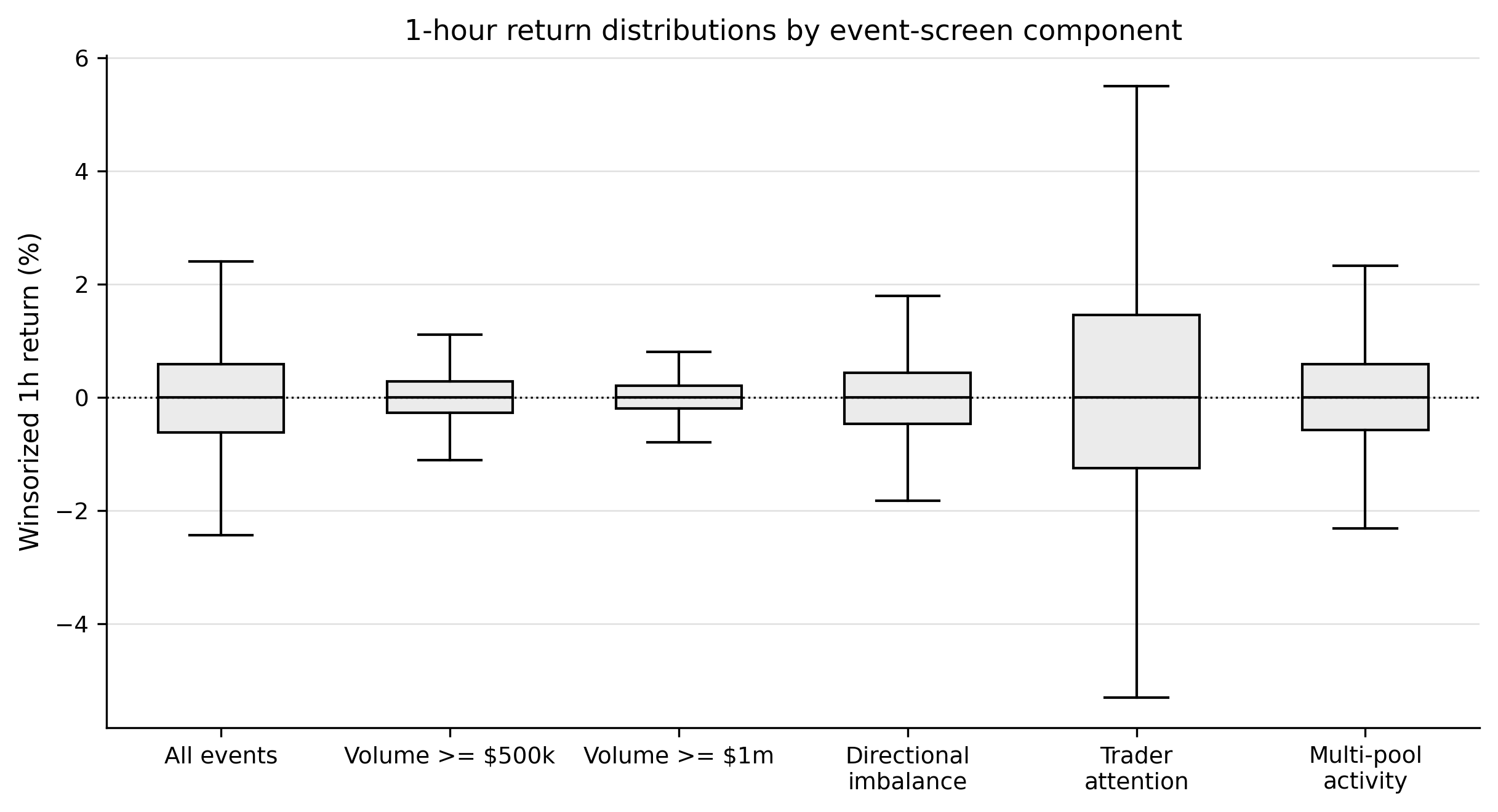}
\caption{Distribution of 1-hour returns by event-screen component.}
\label{fig:event-screen-boxplot}
\end{figure}

\textbf{Table G1. Horizon-level robustness for all tradable event rows.}

\begin{longtable}[]{@{}
  >{\raggedright\arraybackslash\hspace{0pt}}p{(\columnwidth - 12\tabcolsep) * \real{0.1429}}
  >{\raggedright\arraybackslash\hspace{0pt}}p{(\columnwidth - 12\tabcolsep) * \real{0.1429}}
  >{\raggedright\arraybackslash\hspace{0pt}}p{(\columnwidth - 12\tabcolsep) * \real{0.1429}}
  >{\raggedright\arraybackslash\hspace{0pt}}p{(\columnwidth - 12\tabcolsep) * \real{0.1429}}
  >{\raggedright\arraybackslash\hspace{0pt}}p{(\columnwidth - 12\tabcolsep) * \real{0.1429}}
  >{\raggedright\arraybackslash\hspace{0pt}}p{(\columnwidth - 12\tabcolsep) * \real{0.1429}}
  >{\raggedright\arraybackslash\hspace{0pt}}p{(\columnwidth - 12\tabcolsep) * \real{0.1429}}@{}}
\toprule\noalign{}
\begin{minipage}[b]{\linewidth}\raggedright
\textbf{Horizon}
\end{minipage} & \begin{minipage}[b]{\linewidth}\raggedright
\textbf{N}
\end{minipage} & \begin{minipage}[b]{\linewidth}\raggedright
\textbf{Coverage\newline (\%)}
\end{minipage} & \begin{minipage}[b]{\linewidth}\raggedright
\textbf{Raw mean\newline (\%)}
\end{minipage} & \begin{minipage}[b]{\linewidth}\raggedright
\textbf{Winsorized mean\newline (\%)}
\end{minipage} & \begin{minipage}[b]{\linewidth}\raggedright
\textbf{Median\newline (\%)}
\end{minipage} & \begin{minipage}[b]{\linewidth}\raggedright
\textbf{Positive rate\newline (\%)}
\end{minipage} \\
\midrule\noalign{}
\endhead
\bottomrule\noalign{}
\endlastfoot
1h & 548,823 & 99.6 & 0.233 & 0.086 & 0.000 & 48.8 \\
6h & 545,306 & 98.9 & 0.319 & 0.095 & 0.000 & 48.5 \\
24h & 544,125 & 98.7 & 0.460 & 0.059 & -0.005 & 47.2 \\
72h & 541,482 & 98.2 & 0.491 & -0.240 & -0.018 & 46.3 \\
\end{longtable}

Note. Coverage is the share of event rows with a nonmissing forward
return. Winsorized\newline means clip the 1st and 99th percentiles.

\textbf{Table G2. Subperiod stability for selected event screens.}

\begin{longtable}[]{@{}
  >{\raggedright\arraybackslash\hspace{0pt}}p{(\columnwidth - 12\tabcolsep) * \real{0.1429}}
  >{\raggedright\arraybackslash\hspace{0pt}}p{(\columnwidth - 12\tabcolsep) * \real{0.1429}}
  >{\raggedright\arraybackslash\hspace{0pt}}p{(\columnwidth - 12\tabcolsep) * \real{0.1429}}
  >{\raggedright\arraybackslash\hspace{0pt}}p{(\columnwidth - 12\tabcolsep) * \real{0.1429}}
  >{\raggedright\arraybackslash\hspace{0pt}}p{(\columnwidth - 12\tabcolsep) * \real{0.1429}}
  >{\raggedright\arraybackslash\hspace{0pt}}p{(\columnwidth - 12\tabcolsep) * \real{0.1429}}
  >{\raggedright\arraybackslash\hspace{0pt}}p{(\columnwidth - 12\tabcolsep) * \real{0.1429}}@{}}
\toprule\noalign{}
\begin{minipage}[b]{\linewidth}\raggedright
\textbf{Event\newline screen}
\end{minipage} & \begin{minipage}[b]{\linewidth}\raggedright
\textbf{Period}
\end{minipage} & \begin{minipage}[b]{\linewidth}\raggedright
\textbf{Horizon}
\end{minipage} & \begin{minipage}[b]{\linewidth}\raggedright
\textbf{N}
\end{minipage} & \begin{minipage}[b]{\linewidth}\raggedright
\textbf{Winsorized mean\newline (\%)}
\end{minipage} & \begin{minipage}[b]{\linewidth}\raggedright
\textbf{Median\newline (\%)}
\end{minipage} & \begin{minipage}[b]{\linewidth}\raggedright
\textbf{Positive rate\newline (\%)}
\end{minipage} \\
\midrule\noalign{}
\endhead
\bottomrule\noalign{}
\endlastfoot
High-conviction composite & 2024 & 1h & 25,322 & 0.435 & 0.005 & 50.6 \\
High-conviction composite & 2024 & 6h & 25,240 & 0.390 & -0.021 &
48.6 \\
High-conviction composite & 2025 & 1h & 46,594 & 0.160 & 0.000 & 48.8 \\
High-conviction composite & 2025 & 6h & 46,444 & 0.008 & 0.000 & 48.1 \\
High-conviction composite & 2026 Jan & 1h & 5,645 & 0.110 & 0.000 &
49.9 \\
High-conviction composite & 2026 Jan & 6h & 5,619 & 0.043 & -0.000 &
49.7 \\
Trader-attention strict & 2024 & 1h & 18,476 & 0.580 & 0.029 & 50.6 \\
Trader-attention strict & 2024 & 6h & 18,431 & 0.511 & -0.100 & 48.7 \\
Trader-attention strict & 2025 & 1h & 34,455 & 0.221 & 0.000 & 49.1 \\
Trader-attention strict & 2025 & 6h & 34,364 & 0.012 & 0.000 & 48.0 \\
Trader-attention strict & 2026 Jan & 1h & 4,526 & 0.144 & 0.000 &
50.4 \\
Trader-attention strict & 2026 Jan & 6h & 4,507 & 0.076 & -0.000 &
49.7 \\
\end{longtable}

Note. The subperiod table is intended as an audit rather than a new main
result. It confirms that the short-horizon signal is not driven solely
by a single month or by the January 2026 deployment demonstration.

\textbf{Table G3. Full robustness summary by event rule.}

\begin{longtable}[]{@{}
  >{\raggedright\arraybackslash\hspace{0pt}}p{(\columnwidth - 8\tabcolsep) * \real{0.2000}}
  >{\raggedright\arraybackslash\hspace{0pt}}p{(\columnwidth - 8\tabcolsep) * \real{0.2000}}
  >{\raggedright\arraybackslash\hspace{0pt}}p{(\columnwidth - 8\tabcolsep) * \real{0.2000}}
  >{\raggedright\arraybackslash\hspace{0pt}}p{(\columnwidth - 8\tabcolsep) * \real{0.2000}}
  >{\raggedright\arraybackslash\hspace{0pt}}p{(\columnwidth - 8\tabcolsep) * \real{0.2000}}@{}}
\toprule\noalign{}
\begin{minipage}[b]{\linewidth}\raggedright
\textbf{Robustness check}
\end{minipage} & \begin{minipage}[b]{\linewidth}\raggedright
\textbf{Sample or rule}
\end{minipage} & \begin{minipage}[b]{\linewidth}\raggedright
\textbf{N}
\end{minipage} & \begin{minipage}[b]{\linewidth}\raggedright
\textbf{Primary metric}
\end{minipage} & \begin{minipage}[b]{\linewidth}\raggedright
\textbf{Result}
\end{minipage} \\
\midrule\noalign{}
\endhead
\bottomrule\noalign{}
\endlastfoot
Outcome horizon: 1h & All tradable event rows & 548,823 & Winsorized
mean / positive rate & 0.086\% / 48.8\% \\
Outcome horizon: 6h & All tradable event rows & 545,306 & Winsorized
mean / positive rate & 0.095\% / 48.5\% \\
Outcome horizon: 24h & All tradable event rows & 544,125 & Winsorized
mean / positive rate & 0.059\% / 47.2\% \\
Outcome horizon: 72h & All tradable event rows & 541,482 & Winsorized
mean / positive rate & -0.240\% / 46.3\% \\
Event-rule robustness: 1h & High-conviction composite & 77,561 &
Winsorized\newline mean / positive rate & 0.246\% / 49.4\% \\
Event-rule robustness: 6h & High-conviction composite & 77,303 &
Winsorized\newline mean / positive rate & 0.135\% / 48.4\% \\
Event-rule robustness: 1h & Volume + imbalance & 21,926 & Winsorized
mean / positive rate & 0.012\% / 48.8\% \\
Event-rule robustness: 6h & Volume + imbalance & 21,823 & Winsorized
mean / positive rate & 0.012\% / 48.6\% \\
Event-rule robustness: 1h & Trader-attention strict & 57,457 &
Winsorized\newline mean / positive rate & 0.330\% / 49.7\% \\
Event-rule robustness: 6h & Trader-attention strict & 57,302 &
Winsorized\newline mean / positive rate & 0.178\% / 48.3\% \\
\end{longtable}

Note. The high-conviction composite combines volume-imbalance and
trader-attention screens. It is used as a robustness screen, while the
predictive models continue to use the full MFAST-Chain feature set.

\section*{References}\label{references}

Amihud, Y. 2002. Illiquidity and stock returns: Cross-section and
time-series effects. Journal of Financial Markets, 5(1), 31-56.

Arrieta, A. B., Díaz-Rodríguez, N., Del Ser, J., et al. 2020.
Explainable artificial intelligence: Concepts, taxonomies, opportunities
and challenges toward responsible AI. Information Fusion, 58, 82-115.

Breiman, L. 2001. Random forests. Machine Learning, 45, 5-32.

Chen, T., and Guestrin, C. 2016. XGBoost: A scalable tree boosting
system. Proceedings of the ACM SIGKDD International Conference on
Knowledge Discovery and Data Mining, 785-794.

Daian, P., Goldfeder, S., Kell, T., Li, Y., Zhao, X., Bentov, I.,
Breidenbach, L., and Juels, A. 2020. Flash Boys 2.0: Frontrunning,
transaction reordering, and consensus instability in decentralized
exchanges. Proceedings of the IEEE Symposium on Security and Privacy,
910-927.

Dolatsara, H. A., Kibis, E., Caglar, M., Simsek, S., Dag, A., Dolatsara, G. A., and Delen, D. 2022. An interpretable decision-support systems for daily cryptocurrency trading. Expert Systems with Applications, 203, 117409. https://doi.org/10.1016/j.eswa.2022.117409

Gervais, S., Kaniel, R., and Mingelgrin, D. H. 2001. The high-volume
return premium. Journal of Finance, 56(3), 877-919.

Gu, S., Kelly, B., and Xiu, D. 2020. Empirical asset pricing via machine
learning. Review of Financial Studies, 33(5), 2223-2273.

Han, P., Chen, H., Rasool, A., Jiang, Q., and Yang, M. 2025. MFB: A generalized multimodal fusion approach for Bitcoin price prediction using time-lagged sentiment and indicator features. Expert Systems with Applications, 261, 125515. https://doi.org/10.1016/j.eswa.2024.125515

Han, Y., Kim, J., and Enke, D. 2023. A machine learning trading system for the stock market based on N-period Min-Max labeling using XGBoost. Expert Systems with Applications, 211, 118581. https://doi.org/10.1016/j.eswa.2022.118581

Hasbrouck, J. 1991. Measuring the information content of stock trades.
Journal of Finance, 46(1), 179-207.

Jiang, W. 2021. Applications of deep learning in stock market prediction: Recent progress. Expert Systems with Applications, 184, 115537. https://doi.org/10.1016/j.eswa.2021.115537

Kumbure, M. M., Lohrmann, C., Luukka, P., and Porras, J. 2022. Machine learning techniques and data for stock market forecasting: A literature review. Expert Systems with Applications, 197, 116659. https://doi.org/10.1016/j.eswa.2022.116659

Kyle, A. S. 1985. Continuous auctions and insider trading. Econometrica,
53(6), 1315-1335.

Lehar, A., and Parlour, C. A. 2025. Decentralized exchange: The Uniswap
automated market maker. Journal of Finance, 80(1), 321-374.

Liu, Y., Tsyvinski, A., and Wu, X. 2021. Risks and returns of
cryptocurrency. Review of Financial Studies, 34(6), 2689-2727.

Lundberg, S. M., and Lee, S.-I. 2017. A unified approach to interpreting
model predictions. Advances in Neural Information Processing Systems.

Ortu, M., Uras, N., Conversano, C., Bartolucci, S., and Destefanis, G. 2022. On technical trading and social media indicators for cryptocurrency price classification through deep learning. Expert Systems with Applications, 198, 116804. https://doi.org/10.1016/j.eswa.2022.116804

Park, S., and Yang, J.-S. 2024. Machine learning modeling to forecast
uncertainty between capital sudden stop and boom. Expert Systems with
Applications, 237, 121662.

Ribeiro, M. T., Singh, S., and Guestrin, C. 2016. Why should I trust
you? Explaining the predictions of any classifier. Proceedings of the
ACM SIGKDD International Conference on Knowledge Discovery and Data
Mining, 1135-1144.

Smales, L. A. 2022. Investor attention in cryptocurrency markets.
International Review of Financial Analysis, 79, 101972.

Yun, K. K., Yoon, S. W., and Won, D. 2021. Prediction of stock price
direction using a hybrid GA-XGBoost algorithm with a three-stage feature
engineering process. Expert Systems with Applications, 186, 115716.
\end{document}